%% file: main.tex
\documentclass[conference,compsoc,a4paper]{IEEEtran}

\input{macros}

\hypersetup{
  colorlinks=true,
  linkcolor=blue!50!black,
  urlcolor=blue!50!black,
  pdftitle={Aggregate Hash-Based Signatures via Deterministic QUASI}
}

\title{\textbf{Aggregate Hash-Based Signatures via Deterministic QUASI}}
\author{
\IEEEauthorblockN{Maksym Ioffe}
\IEEEauthorblockA{
University of California, \\
Santa Barbara\\
maksym@ucsb.edu
}
\and
\IEEEauthorblockN{Dahlia Malkhi}
\IEEEauthorblockA{
University of California, \\ Santa Barbara\\
dahliamalkhi@gmail.com
}
\and
\IEEEauthorblockN{Benjamin Marsh}
\IEEEauthorblockA{
Sei Labs\\
ben@seinetwork.io
}
\and
\IEEEauthorblockN{Alejandro Ranchal-Pedrosa}
\IEEEauthorblockA{
Sei Labs\\
alejandro@seinetwork.io
}
}

\date{}

\begin{document}
\maketitle

\input{det-abs}

\input{det-intro}

\input{det-prelims}

\input{det-qots}

\input{det-simple}

\input{det-had-ben}

\input{accountability}
\input{related-works}
\input{discussion}

\section*{Acknowledgments}

We benefited from discussions about this work with several people, including Nibesh Shrestha, Shaunak Umarkhedi.

We used ChatGPT (OpenAI) in preparing this paper, in three ways. \emph{Related work:} generative tools were used to
summarize prior work for \Cref{sec:related-works}. We checked every cited reference
against its original source. \emph{Figures and tables:} generative tools were used to produce the
drawing for Figures~1-5 as well as organize data in Table~2 and 
table in Section~6.4. We verified every value
shown. \emph{Proofs:} We used generative tools as an assistant for checking our proofs and the
numerical claims in Sections~4-7. All constructions, theorems, and proofs
were developed and written by the authors, and we take full responsibility
for the paper's content.
% \section*{Acknowledgement}
% We benefited from discussions about this work with several people, including Nibesh Shrestha, Shaunak Umarkhedi. 

\clearpage
\newpage

\bibliographystyle{acm}
\bibliography{references,det-references}

\end{document}

%% file: macros.tex
\usepackage[T1]{fontenc}
\usepackage{microtype}
\usepackage{amsmath,amssymb,amsthm,mathtools}
\usepackage{enumitem}
\usepackage{hyperref}
\usepackage{cleveref}
\usepackage{xspace}
\usepackage{wrapfig}
\usepackage{tabularx}
\usepackage{booktabs}
\usepackage{array}
\usepackage{float}

\usepackage{graphicx}
\usepackage[caption=false,font=normalsize,
            labelfont=sf,textfont=sf]{subfig}

\usepackage{tikz}
\usetikzlibrary{positioning, fit, arrows, calc}
\usetikzlibrary{arrows.meta}
\usetikzlibrary{decorations.pathreplacing}
\definecolor{gold}{RGB}{188,148,47}

\usepackage{adjustbox}

\usepackage{nicefrac}
\usepackage{booktabs}

\usepackage{colortbl}

\newtheorem{proposition}{Proposition}
\newtheorem{theorem}[proposition]{Theorem}
\newtheorem{lemma}[proposition]{Lemma}
\theoremstyle{remark}

\newtheorem{definition}{Definition}

\newcommand{\unforge}{Weak-$f$-Unforgeability\xspace}
\newcommand{\dmin}{\ensuremath{D_{min}}\xspace}

%% file: det-abs.tex
\begin{abstract}
We present deterministic constructions of QUASI, a hash-based,
post-quantum aggregate signature primitive over
pre-validated statements. Surprisingly, each party can
authenticate as few as one byte while a group attests
to the whole input statement. Combining error-correcting codes
with deterministic coordinate assignments, we obtain a range
of tradeoffs between the number of participants, contribution size, and
computational effort. For a $32$-byte statement, our
constructions require only two authenticated bytes per
party with $70$ parties, or one byte with $94$  parties or more. A complementary construction reduces
codeword length and encoding cost at the expense of larger
per-party contributions. All constructions use independent
keys and require no trusted setup or interactive preprocessing.
\end{abstract}

%% file: det-intro.tex
\section{Introduction}

Signature aggregation of hash-based signatures remains one of the open challenges in post-quantum cryptography, articulated in various reports~\cite{BonehGentryLynnShacham03,coinbase-quantum2026} and stated by NIST~\cite[Sections 3.2 and 11.1]{NIST8214C}. 

QUASI~\cite{ioffe2026quasi} aggregates hash-based signatures on a pre-validated
statement by a group of parties. It rests on a surprising discovery: each party
need authenticate only a small subset of the statement's
bytes, while the contributions collectively attest to
the whole. This paper develops deterministic constructions
that turn this insight into substantial savings.
For a statement of $32$ bytes, our constructions allow
each party to authenticate just two bytes in a
$70$-party system, or a single byte in suitable larger
systems, beginning with $94$ parties.

The constructions share a simple operational structure.
Parties independently generate keys for the underlying
hash-based authentication scheme and publish their assigned
coordinate positions alongside their verification keys.
Each party authenticates its assigned coordinates to produce
a \emph{QUASI signature-share} (qShare).
A sufficiently large collection of valid, mutually
non-conflicting qShares forms a publicly verifiable
\emph{joint quorum attestation} (qAttest).
No additional interactive setup or preprocessing is required.

More precisely, consider $n\geq3f+1$ parties, at most $f$
of which are corrupt, that attest to a pre-validated
statement $M\in\mathcal{A}^{m}$ over an alphabet of eight-bit
symbols (bytes). Each party authenticates $d$ assigned bytes of
the statement or its encoding, rather than all $m$ input
bytes. A qAttest contains $2f+1$ qShares, including at
least $f+1$ honest contributions.
The challenge is to ensure that these honest qShares
determine the entire statement, regardless of which parties
the adversary corrupts or excludes.
Our constructions meet this challenge through different
tradeoffs between system size, qShare size, and
computational cost.

Across QUASI instances, established techniques such as
XMSS~\cite{xmss} can manage the underlying one-time
WOTS-family keys. Key management is orthogonal to the
constructions and outside the scope of this work.

\paragraph{\textbf{A simple construction without encoding}}
A simple deterministic construction illustrates why
authenticating less than the full statement is possible,
even in small systems.
For $n=3f+1$, assign each of the $m$ statement bytes
to $2f+1$ parties, rotating assignments to balance the load.
Any collection of $2f+1$ valid, mutually non-conflicting
qShares then includes an honest contribution for every
byte: the contributing quorum intersects each byte's
assigned set in at least $f+1$ parties, at least one of
whom is honest.
The following example has $n=4$, $f=1$, and $m=4$;
each party authenticates $d=3$ bytes.

\begin{center}
\renewcommand{\arraystretch}{1.15}
\setlength{\tabcolsep}{8pt}
\begin{tabular}{c|cccc}
\toprule
Party & $b_1$ & $b_2$ & $b_3$ & $b_4$\\
\midrule
$p_1$ & $\checkmark$ & $\checkmark$ & $\checkmark$ & \\
$p_2$ & $\checkmark$ & $\checkmark$ & & $\checkmark$\\
$p_3$ & $\checkmark$ & & $\checkmark$ & $\checkmark$\\
$p_4$ & & $\checkmark$ & $\checkmark$ & $\checkmark$\\
\bottomrule
\end{tabular}
\end{center}

With balanced assignments, ignoring rounding, each party
authenticates $d=m(2f+1)/(3f+1)$ bytes.
The reduction relative to authenticating the full statement
is $m/d=(3f+1)/(2f+1)$: $4/3$ in the example, approaching
$3/2$ as $f$ grows.

For $n=3f+1$, this coverage requirement is necessary when
authenticating raw statement bytes. If a byte is assigned
to at most $2f$ parties, the adversary can corrupt up to $f$
of them and exclude the remaining assigned parties from a
$2f+1$-party quorum. This leaves a \emph{hole} in the honest
coverage: no honest qShare authenticates the byte,
so the adversary can simply flip its value.
Encoding overcomes this limitation: even when holes remain,
sufficiently many covered coordinates uniquely determine
the statement, enabling substantially greater savings.

\paragraph{\textbf{Encoding changes the assignment problem}}
Let $c:\mathcal{A}^{m}\to\mathcal{A}^{\hat m}$ encode the
statement into a codeword, with expansion
$\lambda=\hat m/m$.
Parties authenticate assigned codeword coordinates.
The verifier checks the authentication of every qShare
and requires every authenticated value to match the
corresponding coordinate of the claimed codeword.
Thus, corrupt parties can change values at their assigned
positions only if those changes do not conflict with
honest qShares in the candidate qAttest.
The adversary wins if the qShares support an
accepted attestation for some $M'\ne M$.

For a Reed--Solomon code of dimension $m$, any $m$ distinct
coordinates uniquely determine the statement.
A sufficient condition for security is therefore that every
set of $f+1$ parties collectively authenticates at least
$m$ distinct coordinates.
Equivalently, such a set leaves at most $\hat m-m$ holes.
For expansion $\lambda=3$, this permits up to
$2\hat m/3$ holes.

The resulting flexibility is substantial: individual
codeword coordinates need not be assigned to $2f+1$ parties.
What matters is the collective coverage of every set of
$f+1$ contributors.

\paragraph{\textbf{The design knobs}}
We organize the design around three knobs:
the code expansion $\lambda$, the system parameters $(n,f)$,
and the number $d$ of bytes authenticated by each party.
Their interaction determines the tradeoffs between
qShare size, number of parties, and computational effort.
We measure contribution-size savings by $m/d$, the reduction
in authenticated bytes relative to authenticating the
full statement.
Serialization overhead, including authentication checksums
and metadata, is outside the scope of this paper.

We present three families of deterministic constructions,
each exploiting a different choice of these knobs.

\paragraph{\textbf{Construction 1: striped coordinates}}
Our first construction in~\Cref{sec:det-exclusive}
 targets bounded system sizes by splitting the statement into short stripes, encoding each stripe separately, and giving each party an exclusive coordinate in every stripe. This assignment ensures that every sufficiently large set of honest contributors recovers every stripe to determine the statement. For a 32-byte statement, a system of 70 parties tolerating 23 corruptions requires each party to authenticate only two bytes, a deterministic $16\times$ reduction, reaching a single byte at 94 parties.

\paragraph{\textbf{Construction 2: cohorts}}
For any larger system, the second construction in~\Cref{sec:det-single} lets each party authenticate only a single byte. Partitioning parties into cohorts across a 187-byte codeword prevents the codeword from exploding. The construction in~\Cref{sec:det-single} supports every system above 94 parties. For a 32-byte statement, this yields a deterministic $32\times$ reduction in authenticated bytes per party.

\paragraph{\textbf{Construction 3: short codewords}}
Our third construction in \Cref{sec:det-had} prioritizes computational efficiency
by combining short Reed--Solomon codewords with a
ternary-tree assignment.
The assignment tightly bounds the number of coordinates
left uncovered by honest contributors, allowing the
codeword expansion to shrink as the system grows.
For a $32$-byte statement, sufficiently large systems
require only two parity bytes, with each party
authenticating at most $12$ bytes.
This construction trades larger per-party contributions
for shorter codewords and inexpensive encoding using
arithmetic linear over $\mathrm{GF}(2)$;
see~\Cref{subsec:codeword}.

\paragraph{\textbf{Scope}}
Together, the constructions demonstrate that deterministic
QUASI can achieve substantial savings through elementary
byte assignments, in some settings reducing each party's
authenticated input to a single byte.
They illustrate complementary choices of the same design knobs: striped assignments for bounded systems, cohort assignments for larger systems, and short codewords for inexpensive computation. We also show how partial signing affects accountability and how balanced layouts restore stronger accountability in~\Cref{sec:accountability}, leaving other combinations of expansion, fault thresholds, and assignment structure for future exploration.

%% file: det-prelims.tex
\section{Preliminaries}
\label{sec:det-prelims}

This paper develops deterministic instances of the QUASI family,
which was introduced in~\cite{ioffe2026quasi}. Below, we recall (almost verbatim) the
QUASI primitive definition from that work. That work also introduces the name QOTS and gives a randomized assignment; the deterministic constructions of \Cref{sec:det-exclusive}, \Cref{sec:det-single}, and \Cref{sec:det-had}, their coverage analysis and lower bounds, and the accountability analysis of \Cref{sec:accountability} are new to this work.
%In~\Cref{sec:generic-quasi}, we present its construction skeleton, which we instantiate here. 
We also review standard
Reed--Solomon encoding and its parameters, and provide a
glossary of notation and terminology in~\Cref{tab:glossary}.

%\MI{TODO: Modify the glossary to reflect the new notation}\alex{changed glossary}.
% @@@@@
\input{det-glossary}

In QUASI, a group of $n$ parties, up to
$f = \lfloor (n-1)/3 \rfloor$ of which may be corrupt,
can produce an attestation about a pre-validated statement
on behalf of quorums of $\geq 2f+1$ parties, 
and no such quorum can forge an attestation, which the honest parties in the quorum did not intend to provide, except with negligible probability\footnote{We set the security guarantee at a conventional level $1-2^{-128}$.}. In this paper, we assume that the adversary can select $f$ parties to corrupt at any point during the protocol execution.

Parties in the QUASI primitive each hold an independently generated private key for signing, similar to multi-signature schemes~\cite{MicaliOhtaReyzin01}; the public keys of all parties are known to everyone. 
Each party contributes a QUASI signature-share (qShare) on a statement, which does not constitute by itself a valid signature on the statement,
akin to classical threshold signature schemes~\cite{DesmedtFrankel91}.
A quorum of qShares produces a joint quorum attestation (qAttest), which is not required to look like a single signature. 
% Furthermore, there are no secrecy guarantees, and a qAttest may reveal and hold accountable who contributed to an attestation, similar to aggregate signature paradigms~\cite{BonehGentryLynnShacham03}. 
Furthermore, there are no secrecy guarantees: a qAttest
exposes which parties participated, as in aggregate
signatures~\cite{BonehGentryLynnShacham03}. Unlike them,
however, partial signing does not automatically implicate
every overlapping signer in a conflict. We analyze this
effect and show how to restore stronger accountability in
Section~\ref{sec:accountability}.

However, while being inspired by signature aggregation schemes, QUASI is not one. It is designed for quorum-based systems to attest to a pre-validated statement,
hence it provides a weaker unforgeability guarantee, called \textit{weak{-}$f${-}unforgeability}, defined below.
The goal is to attest to external parties that the statement is valid.

\medskip

More formally, a QUASI scheme is defined as follows.

\begin{definition}[QUASI]
\label{def:primitive}
A \emph{QUASI} scheme is a tuple of probabilistic polynomial-time
algorithms
$\Pi = (\textsf{qSetup},\, \textsf{qKeyGen},\, \textsf{qShareSign},\,
         \textsf{qCombine},\, \textsf{qVerify})$
involving $n$ parties $p_1, \ldots, p_n$ and a threshold
$f$ with $1 \le f \le n$, defined as follows.

\begin{itemize}

\item $\textsf{qSetup}(1^\kappa, n, f)\to \mathsf{pp}$.
  On input a security parameter $\kappa$, and environment parameters $n$ and $f$, outputs public parameters
  $\mathsf{pp}$ shared by all parties, including:
  a description of the statement space $\mathcal{M}$ over an alphabet $\mathcal{A}$; 
  an error-correcting code  $c(\cdot)$ over $\mathcal{M}$ which includes an expansion parameter $\lambda$;  
  the QUASI signature-share (qShare) space $\Sigma_{\mathsf{sh}}$ which includes a qShare size parameter $d$;
  and the quorum attestation (qAttest) space $\Sigma$.

\item $\textsf{qKeyGen}(\mathsf{pp}) \to (\mathsf{vk}_i,\, \mathsf{sk}_i)$.
  A randomized algorithm run \emph{independently} by each party
  $p_i$; outputs a verification key $\mathsf{vk}_i$ and a signing key
  $\mathsf{sk}_i$.
  The combined verification key is
  $\mathsf{VK} = (\mathsf{vk}_1, \ldots, \mathsf{vk}_n)$.

\item $\textsf{qShareSign}(\mathsf{pp},\, \mathsf{sk}_i,\, M) \to \sigma_i$.
  On input the public parameters, party $p_i$'s signing key, and a
  statement $M \in \mathcal{M}$, outputs a \emph{QUASI signature-share} (qShare)
  $\sigma_i \in \Sigma_{\mathsf{sh}}$.
  A qShare does not constitute a valid signature over $M$ on its own.

\item $q\textsf{Combine}(\mathsf{pp},\, \mathsf{VK},\,
                        S,\, M,\, \{\sigma_i\}_{i \in S}) \to \sigma
                        \;\text{or}\; \bot$.
On input the public parameters, the combined verification key, an
  index set $S \subseteq [n]$ with $|S| \ge 2f+1$, a statement $M$, and
  the qShares $\{\sigma_i\}_{i \in S}$, outputs either a
  qAttest $\sigma \in \Sigma$ or a failure symbol $\bot$.

\item $\textsf{qVerify}(\mathsf{pp},\, \mathsf{VK},\, M,\, \sigma)
      \to \{0, 1\}$.
  On input the public parameters, the combined verification key, a
  statement $M$, and a purported qAttest $\sigma$, outputs
  $1$ (accept) or $0$ (reject).

\end{itemize}

\noindent
QUASI requires the following properties.

\paragraph{\textbf{Correctness}}
For all $\mathsf{pp} \leftarrow \textsf{qSetup}(1^\kappa, n, f)$, all
$(\mathsf{vk}_i, \mathsf{sk}_i) \leftarrow \textsf{qKeyGen}(\mathsf{pp})$,
all statements $M \in \mathcal{M}$, all index sets $S \subseteq [n]$
with $|S| \ge 2f+1$, and all shares
$\sigma_i \leftarrow \textsf{qShareSign}(\mathsf{pp}, \mathsf{sk}_i, M)$
for $i \in S$:\[
  \Pr\left[
    \begin{array}{l}
      \sigma \leftarrow \textsf{qCombine}(\mathsf{pp},\mathsf{VK},S,M,
        \{\sigma_i\}_{i\in S}) :\\[2pt]
      \textsf{qVerify}(\mathsf{pp},\mathsf{VK},M,\sigma) = 1
    \end{array}
  \right] = 1
\] 

\paragraph{\textbf{\unforge}}
For all $\mathsf{pp} \leftarrow \textsf{qSetup}(1^\kappa,n,f)$, all
$(\mathsf{vk}_i, \mathsf{sk}_i) \leftarrow \textsf{qKeyGen}(\mathsf{pp})$,
all probabilistic polynomial-time adversaries $\mathcal{A}$
controlling a coalition $\mathcal{C} \subset [n]$ of corrupted parties
with $|\mathcal{C}| \leq f$, having access to a signing oracle $O^M$ which is allowed to make $qShareSign(\mathsf{pp}, \mathsf{sk}_i, M)$ requests only on a pre-validated $M$\footnote{This oracle definition distinguishes QUASI from traditional threshold-unforgeability: in the latter, the adversary 
has access to a signing oracle $O^{\mathcal{Q}}$ which is allowed to make $qShareSign(\mathsf{pp}, \mathsf{sk}_i, M')$ requests on any $M' \in \mathcal{Q}$. That is, it allows the adversary to query honest parties on a set  $\mathcal{Q}$ of statements, rather than a unique statement $M$.}: \begin{multline*}
  \Pr\Big[\,
    \textsf{qVerify}(\mathsf{pp},\mathsf{VK},M^*,\sigma^*) = 1
    \;\Big|\; M^* \neq M, \\
    \sigma^* \leftarrow \mathcal{A}^{\textsf{O}^M}\big(\mathsf{pp},\mathsf{VK},
      \{\mathsf{sk}_i\}_{i\in\mathcal{C}}\big)
  \,\Big] \le \mathsf{negl}(\kappa).
\end{multline*}

\end{definition}

\subsection{QUASI in Practice}

Our primary complexity measure is the number of symbols
authenticated per party. For a statement of $m$ fixed-size
symbols and qShares authenticating $d$ symbols, the reduction
factor is $m/d$. This measure excludes serialization overhead
and key management, which we treat as orthogonal to the
construction.

Operating QUASI is nevertheless simple: it requires no
interactive setup or special preprocessing. For each context,
parties independently generate QUASI-OTS keys for their
$d$ assigned symbols and publish the corresponding positions
alongside their verification keys, without coordination or
trusted setup. Each party authenticates those symbols to
produce its qShare. Any entity can form a qAttest by collecting
$2f+1$ valid, mutually non-conflicting qShares.
Across instances, established techniques such as
XMSS~\cite{xmss} can manage the underlying one-time WOTS-family
keys.

\subsection{Expanding Input to a Codeword} \label{subsec:codeword}

A key building block employed in QUASI constructions is a Reed-Solomon (RS) encoding, denoted $c(\cdot)$, over statements $M \in \mathcal{M}$ (other codes may be substituted if needed). We recap the main RS parameters here.

An encoded statement $c(M)$ is represented as a vector of $\hat m=|c(M)|/w$ symbols over an alphabet of $w$-bit symbols. 
RS employs polynomials over $GF(2^w)$, and therefore, in order to be able to encode $\hat m$ interpolation points, the field GF($2^w$) must have size at least $\hat m$, i.e., $2^w \geq \hat m$. The encoded statement size $\hat m$ has length \textit{code-expansion} $\times$ \textit{hash size}. Therefore, in practice, a convenient choice is $w=8$, covering up to 256-byte codewords, and benefiting from having standard, optimized open-source Reed-Solomon libraries. 
For small systems, Reed--Solomon encoding can use
$\mathrm{GF}(2^8)$, whose arithmetic requires only XORs
and small polynomial multiplications and reductions over
$\mathrm{GF}(2)$.

With a code of size $\hat{m} = |c(M)| = \lambda m$, two codewords differ in at least $\dmin \coloneqq (\lambda-1)m+1$ symbols.
The factor $\lambda = \hat{m}/m$ is called the expansion factor. 

%for a shorter codeword and inexpensive encoding.
%A suitable symbol code over $\mathrm{GF}(2^8)$ uses
%arithmetic that is linear over $\mathrm{GF}(2)$,
%allowing efficient implementations with XOR operations
%and fixed binary linear maps.

%% file: det-glossary.tex
\begin{table}[t]
\caption{Glossary of notation.}
\label{tab:glossary}
\centering
\scriptsize
\setlength{\tabcolsep}{4pt}
\renewcommand{\arraystretch}{1.3}
\arrayrulecolor{black!35}
\begin{tabularx}{\columnwidth}{@{} l l >{\raggedright\arraybackslash}X @{}}
\hline
\rowcolor{gray!20}
\textbf{Term} & \textbf{Notation} & \textbf{Meaning} \\
\hline
Statement & $M,\, m$ & Pre-validated input of $m$ symbols ($M \in \mathcal{A}^m$) \\
\rowcolor{gray!8}
Symbol space & $\mathcal{A}$ & Alphabet of $8$-bit symbols ($\mathcal{A}=\{0,1\}^8$) \\
Codeword & $c(M),\, \hat{m},\, \lambda, \dmin$ & RS encoding of length $\hat{m}$, expansion $\lambda=\hat{m}/m$, minimum distance \dmin \\
\rowcolor{gray!8}
Symbol & $b_j,\, c_j,\, c(M)|_j$ & The $j$-th symbol of $M$ or $c(M)$ \\
QOTS & $\Pi_{\mathsf{QOTS}}$ & One-time hash-based signature on $d$ symbols \\
\rowcolor{gray!8}
\begin{tabular}[c]{@{}l@{}}
  QOTS signing\\
  parameters
\end{tabular}
& $\mathsf{vk}_i^{\mathsf{QOTS}},\,
   \mathsf{sk}_i^{\mathsf{QOTS}},\, \tau_i$
& Party $p_i$'s signing key $\mathsf{sk}_i^{\mathsf{QOTS}}$,
  public key $\mathsf{vk}_i^{\mathsf{QOTS}}$, and signature $\tau_i$ \\
 
\rowcolor{gray!8}
Assignment & $a_i$ & Party $p_i$'s deterministic $d$-symbol word \\
qShare &  $\mathsf{vk}_i$, $\mathsf{sk}_i$, $\sigma_i$ & Party $p_i$'s QUASI signature-share $\sigma_i$, using secret key $\mathsf{sk}_i$ and verification key $\mathsf{vk}_i$\\
\rowcolor{gray!8}
qAttest & $\sigma$ & Quorum attestation of $2f{+}1$ valid qShares \\
\hline
\end{tabularx}
\arrayrulecolor{black}
\end{table}

%% file: det-qots.tex
\section{QOTS}

\begin{figure*}[t]
    \centering
    \resizebox{0.95\linewidth}{!}{%
        \input{images/mini-QOTS-figure}
    }
    \caption{QOTS per input byte $b$. Each chain contains $255$ hash iterations. Exposed values are denoted in rectangles.}
    \label{fig:mini-qots}
\end{figure*}
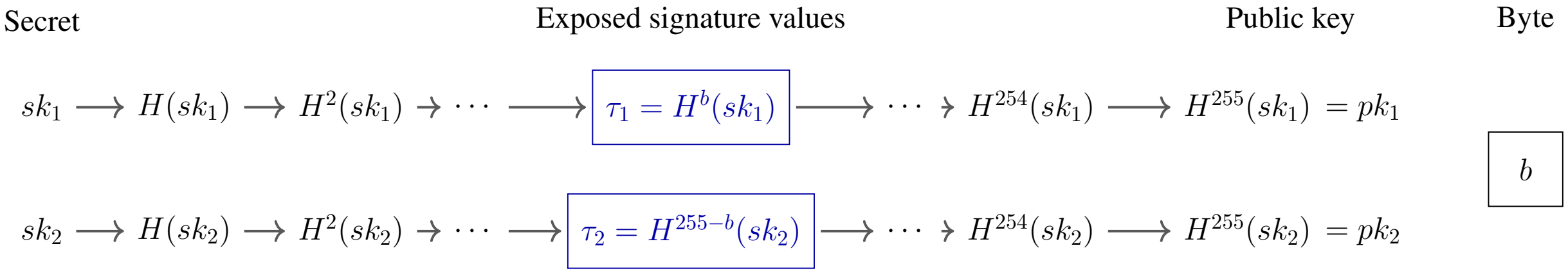

A key underlying building block in QUASI is \textit{QOTS}, a hash-based, one-time signature scheme for $d$-symbol authentication.
QOTS borrows largely from WOTS~\cite{xmss}, but is optimized for extremely short inputs.
For inputs of $3$ bytes or longer, QOTS simply reverts to WOTS\footnote{We retain the name QOTS from\cite{ioffe2026quasi}, but optimize for small $d$.}.

Let $\mathcal{A}=\{0,1\}^{8}$ be the symbol alphabet.
Its standard signing interface is:

\begin{equation*}
\begin{aligned}
\Pi_{\mathsf{QOTS}} = (&
\textsf{Setup}_{\mathsf{QOTS}},
\textsf{KeyGen}_{\mathsf{QOTS}},\\
&
\textsf{Sign}_{\mathsf{QOTS}},
\textsf{Verify}_{\mathsf{QOTS}}).
\end{aligned}
\label{eq:qots}
\end{equation*}

% ...........................
\paragraph{\textbf{Single byte authentication}}

Here we specialize the general construction to $d=1$, retaining $d$ in the notation for consistency.
Let $H:\{0,1\}^{\kappa}\to\{0,1\}^{\kappa}$.
Write $H^t$ for the $t$-fold iteration of $H$, with
$H^0(x)=x$. We instantiate QOTS using base-$256$ hash
chains and a complementary checksum for each input byte.

\begin{itemize}
\item
$\textsf{Setup}_{\mathsf{QOTS}}(1^\kappa,d)
\to\mathsf{pp}_{\mathsf{QOTS}}$.
Output public parameters specifying $\kappa$, $d$, $H$,
the word space $\mathcal{A}^{d}$. Encode a value $v$  with a
WOTS-inspired encoded pair $(v,255-v)$.
An encoded pair uses two independent hash chains of
length $255$.
The signing-key, verification-key, and signature spaces
are each $(\{0,1\}^{\kappa})^{2}$.

\item
$\textsf{KeyGen}_{\mathsf{QOTS}}(\mathsf{pp}_{\mathsf{QOTS}})
\to(\mathsf{vk}^{\mathsf{QOTS}},\mathsf{sk}^{\mathsf{QOTS}})$.
Independently sample
\[
  sk_1,sk_2\gets\{0,1\}^{\kappa},
\]
and compute
\[
  pk_1=H^{255}(sk_1),
  \qquad
  pk_2=H^{255}(sk_2).
\]
Output
\[
  \mathsf{sk}^{\mathsf{QOTS}}=(sk_1,sk_2),
  \qquad
  \mathsf{vk}^{\mathsf{QOTS}}=(pk_1,pk_2).
\]

\item
$\textsf{Sign}_{\mathsf{QOTS}}
(\mathsf{pp}_{\mathsf{QOTS}},\mathsf{sk}^{\mathsf{QOTS}},a)
\to\tau$.
For a byte $a\in\mathcal{A}$, let
$v\in\{0,\ldots,255\}$ be its integer value.
Encode it as $(v,255-v)$, including its complementary
checksum digit, and output
\[
  \tau=(\tau_1,\tau_2)
  =\bigl(H^v(sk_1),\,H^{255-v}(sk_2)\bigr).
\]

\item
$\textsf{Verify}_{\mathsf{QOTS}}
(\mathsf{pp}_{\mathsf{QOTS}},\mathsf{vk}^{\mathsf{QOTS}},a,\tau)
\to\{0,1\}$.
Reject malformed inputs. Otherwise, parse
$\tau=(\tau_1,\tau_2)$ and let $v$ be the integer value
of the byte $a\in\mathcal{A}$.
Accept if and only if
\[
  H^{255-v}(\tau_1)=pk_1,
  \qquad
  H^v(\tau_2)=pk_2.
\]
\end{itemize}

\Cref{fig:mini-qots} illustrates the QOTS scheme for one
input byte.

\medskip
\noindent
We next establish correctness and give the one-time
unforgeability argument.

% .............................
\paragraph{\textbf{One-time unforgeability}}
The adversary receives the verification-key endpoints
$\mathsf{vk}^{QOTS} = (\mathsf{pk}_1,\mathsf{pk}_2)$ and a signature
$\tau=(\tau |_1,\tau |_2)$ on a chosen byte of value $v$.
Its goal is to produce a signature
$\tau^*=(\tau^* |_1,\tau^* | _2)$ on a different value
$v^*\ne v$ such that
\[
H^{255-v^*}(\tau^* |_1)=\mathsf{pk}_1,
\qquad
H^{v^*}(\tau^* |_2)=\mathsf{pk}_2.
\]
% \alex{KeyGen and Verify use $pk_1, pk_2$ and $\tau_1, \tau_2$, this proof switches to $vk|_1, vk|_2$ and Figure~1 uses $\sigma_1, s_2$. Should we unify on $pk_1, pk_2$ and $\tau_1, \tau_2$?} \MI{Ok, will make this consistent}
If $v^*<v$, the first component requires a value earlier
than the exposed point on the first chain.
If $v^*>v$, the second component requires a value earlier
than the exposed point on the second chain.
Thus, a forgery requires either moving backward along a
hash chain or finding an alternative chain reaching the
same endpoint. Under the underlying hash-chain
preimage- and second-preimage-resistance assumptions,
either event has negligible probability.

Crucially, the complementary chain prevents the adversary
from forging merely by advancing along the first chain:
increasing the authenticated value advances the first
component but requires moving backward along the second.
Consequently, a signature on one byte does not permit
authentication of a different byte, except with negligible
probability. The same argument applies independently to
any changed position in a multi-byte input.

Each pair of chains must be used to authenticate at most
one input byte.

\paragraph{\textbf{Two-byte authentication}}
For two input bytes with values $v_1,v_2\in\{0,\ldots,255\}$,
the two complementary chains can be replaced by a single
checksum chain of length $510$. Independently sample
$\mathsf{sk}_{\mathrm{chk}}
\xleftarrow{}\{0,1\}^{\kappa}$ and publish
$\mathsf{pk}_{\mathrm{chk}}
=H^{510}(\mathsf{sk}_{\mathrm{chk}})$.
The resulting signature is
\[
  \tau=
  \bigl(
    H^{v_1}(\mathsf{sk}_1),\,
    H^{v_2}(\mathsf{sk}_2),\,
    H^{510-v_1-v_2}(\mathsf{sk}_{\mathrm{chk}})
  \bigr).
\]
Verification advances the first two components by
$255-v_1$ and $255-v_2$ steps, respectively, and the
checksum component by $v_1+v_2$ steps, checking each
against its verification-key endpoint.
This reduces both the signature and the verification key
from four to three $\kappa$-bit hash values, while preserving
the total chain length of $255+255+510=1{,}020$ hash steps.

% ..................
\paragraph{\textbf{Authenticating three or more bytes}}
For $d\geq3$, concatenate the $d$ selected input bytes
in their prescribed order to form a word
$a\in\mathcal{A}^{d}$, and authenticate $a$ using
standard WOTS encoding and signing, including its checksum.

%% file: images/mini-QOTS-figure.tex
% Requires \usepackage{tikz}.
\begin{tikzpicture}[
  x=1cm,
  y=1cm,
  scale=0.7,
  transform shape,
  every node/.style={
    font=\Large,
    inner sep=3pt
  },
  exposed/.style={
    draw=blue!65!black,
    text=blue!65!black,
    fill=white,
    rectangle,
    minimum height=12mm,
    inner sep=6pt
  },
  chain/.style={
    ->,
    thick,
    black!65,
    shorten <=2pt,
    shorten >=2pt
  }
]

% Column headings.
\node at (0,1.4) {Secret};
\node at (10.5,1.4) {Exposed signature values};
\node at (20.2,1.4) {Public key};
\node at (24,1.4) {Byte};

% Two complementary chains for one byte b.
\foreach \j/\power/\yy in {
  1/{b}/0,
  2/{255-b}/-2
}{
  \node (chain-\j-0) at (0,\yy)
    {$sk_{\j}$};

  \node (chain-\j-1) at (2.3,\yy)
    {$H(sk_{\j})$};

  \node (chain-\j-2) at (5,\yy)
    {$H^2(sk_{\j})$};

  \node (chain-\j-dots-left) at (7,\yy)
    {$\cdots$};

  \node[exposed] (chain-\j-sig) at (10.5,\yy)
    {$\tau_{\j}=H^{\power}(sk_{\j})$};

  \node (chain-\j-dots-right) at (14,\yy)
    {$\cdots$};

  \node (chain-\j-254) at (16,\yy)
    {$H^{254}(sk_{\j})$};

  \node (chain-\j-255) at (19.5,\yy)
    {$H^{255}(sk_{\j})$};

  \node[anchor=west] at (chain-\j-255.east)
    {$=pk_{\j}$};

  \draw[chain]
    (chain-\j-0.east)
    -- (chain-\j-1.west);
  \draw[chain]
    (chain-\j-1.east)
    -- (chain-\j-2.west);
  \draw[chain]
    (chain-\j-2.east)
    -- (chain-\j-dots-left.west);
  \draw[chain]
    (chain-\j-dots-left.east)
    -- (chain-\j-sig.west);
  \draw[chain]
    (chain-\j-sig.east)
    -- (chain-\j-dots-right.west);
  \draw[chain]
    (chain-\j-dots-right.east)
    -- (chain-\j-254.west);
  \draw[chain]
    (chain-\j-254.east)
    -- (chain-\j-255.west);
}

\node[
  draw,
  minimum width=12mm,
  minimum height=12mm
] at (24,-1) {$b$};

\end{tikzpicture}

%% file: det-simple.tex
\section{Deterministic Assignment with Tiny qShares}

In this section, we instantiate QUASI with a deterministic assignment that exhibits a substantially reduced number of bytes signed per party beyond the example presented in the introduction. By leveraging an error-correcting code, we demonstrate how to design an assignment that minimizes each party's contribution. Our constructions are suited even for small to medium systems.
In particular, the two constructions below reduce each party's contribution to a single byte ($d = 1$) for every $n \ge 94$ while keeping the codeword length bounded. For $n < 94$, the per party contribution grows to the minimal number of bytes which are (inevitably) needed to cover the input. 

Unlike randomized assignments, which must assign extra symbols per party to keep the failure probability negligible, deterministic assignments guarantee no failure. When the participant set is stable or changes infrequently, deterministically fixing public coordinate mappings once also avoids per-round resampling and permits tighter parameters. 

We first give a high-level intuition about the two constructions, and then proceed with a formal definition and argument of correctness.

% .........
\paragraph{\textbf{The $n < 94$ case in a nutshell}} 
Briefly, the $n < 94$ case works as follows.
Since a qAttest contains $f+1$ qShares by honest parties,  
we can divide the message into \textit{stripes} of at most $f+1$ bytes (the last stripe may be smaller than $f+1$), and expand each stripe using an error-correcting code of length $n$, the number of parties. This allows every party to independently sign one byte within each stripe. Consequently, any collection of $f+1$ honest parties jointly sign $f+1$ distinct bytes per stripe that uniquely define the stripe.     

We can describe step-by-step execution as follows: 

\begin{enumerate}[
    label=\arabic*),
    leftmargin=*,
    labelsep=0.5em,
    itemsep=2pt,
    topsep=3pt,
    parsep=0pt
]
    \item \textbf{Partition.}
    Partition $M$ into $d=\lceil m/(f+1)\rceil$
    stripes $S_1,\ldots,S_d$, each containing
    at most $f+1$ bytes.

    \item \textbf{Encode.}
    Encode each stripe $S_i$ into an $n$-byte
    Reed--Solomon codeword $c(S_i)$.

    \item \textbf{Authenticate.}
    Party $p_j$ authenticates coordinate $j$
    of every codeword: $d$ bytes in total.
\end{enumerate}

Figure \ref{fig:quasi-striping} demonstrates the construction for $n = 70$ (with $f = 23$). The original message is split into two stripes (of length 24 and 8 bytes) each of which is expanded to $70$ bytes. Every party signs its assigned byte in each encoded stripe. qShares of size $2$ are collected and $47$ non-conflicting qShares define a qAttest provided that they all correspond to the same message $M$.   

\paragraph{\textbf{The $n \geq 94$ case in a nutshell}} 
To address larger systems, we partition parties into \emph{cohorts} of size up to $\hat m \leq 187$, and expand the message into a codeword of size $\hat m$. This allows assigning exactly one codeword byte to each party in every cohort. 
Partitioning is needed to bound the codeword length: in theory, expanding the message according to length $n$ could result in a simple assignment strategy. Unfortunately, this approach does not scale to a large number of parties, as greater expansion requires larger code symbols and computational overhead. Hence, our strategy that accommodates any $n$ greater than 94, using relatively small constant expansion, while requiring each participant to sign only a single byte. 

Fixing a single 187-byte Reed-Solomon code allows the same encoding to serve every $n \geq 94$ uniformly while still accommodating changes in system size or cohort layout. Because each party authenticates only its assigned coordinate, unused bytes add no signing overhead, while any $f+1 \ge 32$ honest contributors still cover at least $32$ distinct bytes, guaranteeing a secure assignment for any participating quorum. This design choice guarantees a secure assignment for any combination of participating parties, while other code lengths may be selected similarly.  

\input{images/tiny-qshare}

The steps for the analogous construction for $n \geq 94$ proceed as follows: 

\begin{enumerate}[
    label=\arabic*),
    leftmargin=*,
    labelsep=0.5em,
    itemsep=2pt,
    topsep=3pt,
    parsep=0pt
]
    \item \textbf{Encode.}
    Encode $32$ data bytes into $187$ codeword bytes.

    \item \textbf{Partition.}
    Partition the parties into $K=\lfloor n/94\rfloor$
    cohorts, each with $94$--$187$ members.

    \item \textbf{Authenticate.}
    Within each cohort, assign a distinct coordinate
    to each party. Each party authenticates one byte;
    each coordinate has at most $K$ assigned parties.
\end{enumerate}
Figure \ref{fig:quasi-cohor} demonstrates the construction for $n = 284$ (with $f=94$). The entire original message is encoded to the 187-byte codeword. Every party within each cohort signs its assigned byte, and no byte is signed by more than $3$ parties. The figure also demonstrates that as long as each cohort follows a well-defined assignment rule, the assignment remains flexible and may include different contiguous parts of the codeword as well as disjoint segments. In this particular example, the three cohorts use specific assignment strategies, ensuring that any collection of $95$ honest signers uniquely determines the original message $M$.

The constructions presented above achieve a significant improvement in per party contribution in comparison with per-party full signatures. We demonstrate the results for a sample of concrete values in \Cref{tab:tiny-qshare}. 

% ...............
\input{det-simple-small}
\input{det-simple-large}

\input{det-correctness}

%% file: images/tiny-qshare.tex
\begin{table}[t]
\centering
\scriptsize
\setlength{\tabcolsep}{4pt}
\renewcommand{\arraystretch}{1.3}
\arrayrulecolor{black!35}
\begin{tabular}{@{}ccc@{}}
\hline
\rowcolor{gray!20}
\shortstack[c]{\textbf{Total parties}\\$n\,(f)$} &
\shortstack[c]{\textbf{Size of expanded}\\\textbf{message} $\hat{m}$} &
\shortstack[c]{\textbf{Per-party}\\\textbf{contribution} $d$} \\
\hline
$10\,(3)$     & 80  & 8 \\
\rowcolor{gray!8}
$16\,(5)$     & 96  & 6 \\
$31\,(10)$    & 93  & 3 \\
\rowcolor{gray!8}
$70\,(23)$    & 140 & 2 \\
$91\,(30)$    & 182 & 2 \\
\rowcolor{gray!8}
$\geq94\,(\geq31)$ & 187 & 1 \\
\hline
\end{tabular}
\arrayrulecolor{black}
\vspace{6pt}
\caption{Expanded message size and per-party contribution.}
\label{tab:tiny-qshare}
\end{table}

%% file: det-simple-small.tex
\subsection{The Striped Deterministic Construction}
\label{sec:det-exclusive}

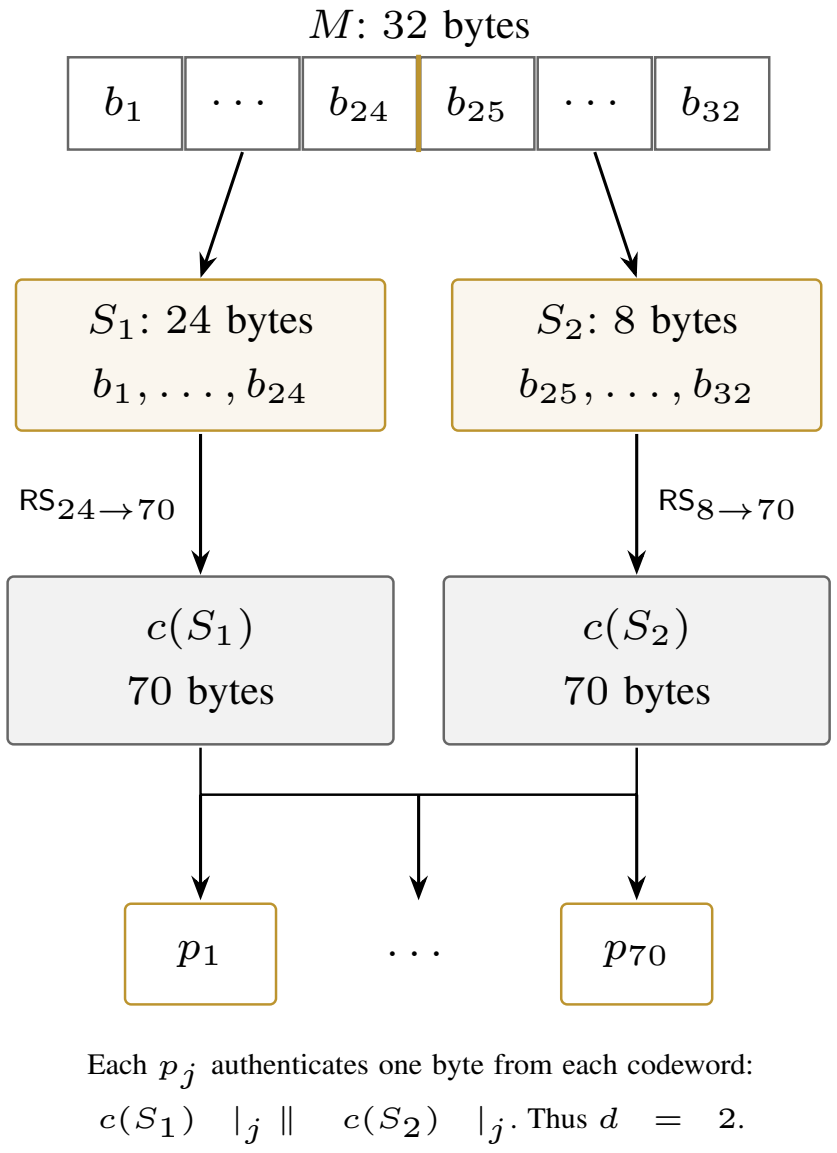
\begin{figure}
    \centering
    \resizebox{0.75\linewidth}{!}{%
        \input{images/quasi-striped-figure}
    }
    \caption{Assignment for $n < 94$ via striping.}
    \label{fig:quasi-striping}
\end{figure}

% -----------

We proceed with a formal description of our small system construction, i.e., $n < 94$.

Recall that $\mathcal{A}$ consists of $8$-bit symbols (bytes).
Represent an $m$-byte statement as
$M\in\mathcal{A}^{m}$ and divide it into $d=\left\lceil m/(f+1)\right\rceil$ stripes $M=M^{(1)}\parallel\cdots\parallel M^{(d)}$.
Each stripe contains $f+1$ bytes, except possibly the last.
Write $k_\ell=|M^{(\ell)}|\leq f+1$.

Encode each stripe using the length-$n$, dimension-$k_\ell$
Reed--Solomon code $c(\cdot)$ described in
\Cref{sec:det-prelims}. Its minimum distance is
\[
D_{min, \ell}=n-k_\ell+1.
\]
Here, the input length determines the dimension of $c(\cdot)$.
The full encoded statement is the concatenation
\[
c(M^{(1)})\parallel\cdots\parallel c(M^{(d)}),
\]
with total length $\hat m=dn$ bytes.

Party $p_i$ is assigned coordinate $i$ in every encoded stripe.
It authenticates the $d$-byte word
\[
a_i(M)\coloneqq
c(M^{(1)})|_i\parallel\cdots\parallel c(M^{(d)})|_i
\]
using QOTS.

Any $f+1$ parties cover $f+1$ distinct coordinates in each stripe,
leaving $n-f-1$ coordinates uncovered. Since
\[
n-f-1<n-k_\ell+1=D_{min, \ell},
\]
two codewords agreeing on the covered coordinates cannot differ:
their distance would be less than $D_{min, \ell}$.
Thus, the covered coordinates uniquely determine each encoded
stripe and, by injectivity of the encoding, the entire statement.
In total, each party authenticates $\lceil m/(f+1)\rceil$ bytes.

\medskip
The QUASI API is implemented as follows:

\paragraph{$\textsf{qSetup}(1^\kappa,n,f)\to\mathsf{pp}$}

Check that $3f+1\leq n<94$; otherwise, output $\bot$.
Fix the statement length $m$, the stripe lengths
$k_1,\ldots,k_d$, and the corresponding length-$n$
Reed--Solomon encodings from \Cref{sec:det-prelims}.
Run
\[
\mathsf{pp}_{\mathsf{QOTS}}
\leftarrow
\textsf{Setup}_{\mathsf{QOTS}}(1^\kappa,d).
\]
Output public parameters specifying
$n,f,m,d$, the stripe lengths, the encodings, and
$\mathsf{pp}_{\mathsf{QOTS}}$.
The statement space is $\mathcal{M}=\mathcal{A}^{m}$.

\paragraph{$\textsf{qKeyGen}(\mathsf{pp})
\to(\mathsf{vk}_i,\mathsf{sk}_i)$}

Party $p_i$ independently generates
\[
(\mathsf{vk}^{\mathsf{QOTS}}_i,
 \mathsf{sk}^{\mathsf{QOTS}}_i)
\leftarrow
\textsf{KeyGen}_{\mathsf{QOTS}}
(\mathsf{pp}_{\mathsf{QOTS}}).
\]
Set
\[
\mathsf{vk}_i=(i,\mathsf{vk}^{\mathsf{QOTS}}_i),
\qquad
\mathsf{sk}_i=(i,\mathsf{sk}^{\mathsf{QOTS}}_i).
\]
The registered verification keys form
$\mathsf{VK}=(\mathsf{vk}_1,\ldots,\mathsf{vk}_n)$.

\paragraph{$\textsf{qShareSign}
(\mathsf{pp},\mathsf{sk}_i,M)\to\sigma_i$}

For a pre-validated statement $M\in\mathcal{M}$,
encode its stripes and compute
\[
a_i(M)=
c(M^{(1)})|_i\parallel\cdots\parallel c(M^{(d)})|_i.
\]
Output
\[
\sigma_i\leftarrow
\textsf{Sign}_{\mathsf{QOTS}}
\bigl(
\mathsf{pp}_{\mathsf{QOTS}},
\mathsf{sk}^{\mathsf{QOTS}}_i,
a_i(M)
\bigr).
\]
Each QOTS key pair is used for at most one
$\textsf{qShareSign}$ invocation.

\paragraph{$\textsf{qCombine}
(\mathsf{pp},\mathsf{VK},S,M,\{\sigma_i\}_{i\in S})
\to\sigma\text{ or }\bot$}

Require $S\subseteq[n]$ and $|S|=2f+1$.
Form
\[
\sigma=\{(i,\sigma_i):i\in S\}
\]
and output it if
$\textsf{qVerify}(\mathsf{pp},\mathsf{VK},M,\sigma)=1$;
otherwise, output $\bot$.
Combining requires only collecting the shares, with no SNARK
or interactive combining protocol.

\paragraph{$\textsf{qVerify}
(\mathsf{pp},\mathsf{VK},M,\sigma)\to\{0,1\}$}

Reject malformed inputs, statements outside $\mathcal{M}$,
and attestations not containing exactly $2f+1$ distinct
registered parties.

Encode the stripes of $M$.
For every $(i,\sigma_i)\in\sigma$, compute $a_i(M)$ and check
\[
\textsf{Verify}_{\mathsf{QOTS}}
\bigl(
\mathsf{pp}_{\mathsf{QOTS}},
\mathsf{vk}^{\mathsf{QOTS}}_i,
a_i(M),
\sigma_i
\bigr)=1.
\]
Accept if and only if all checks pass.
Verification requires exact agreement with the claimed
statement's encoded stripes; it does not correct conflicting
authenticated values.

%% file: images/quasi-striped-figure.tex
\centering
\begin{tikzpicture}[
  x=1cm,y=1cm,scale=.95,transform shape,
  every node/.style={font=\scriptsize},
  byte/.style={draw=black!60,minimum width=6.8mm,
               minimum height=5.5mm,inner sep=0pt},
  stripe/.style={draw=gold,fill=gold!8,rounded corners=1pt,
                 minimum width=22mm,minimum height=9mm,
                 align=center,inner sep=1pt},
  code/.style={draw=black!60,fill=black!5,rounded corners=1pt,
               minimum width=23mm,minimum height=10mm,
               align=center,inner sep=1pt},
  party/.style={draw=gold,rounded corners=1pt,
                minimum width=9mm,minimum height=6mm,
                inner sep=1pt},
  flow/.style={-{Stealth[length=1.4mm]},line width=.5pt}
]
\node at (0,4.65) {$M$: $32$ bytes};
\foreach \x/\v in {-1.75/b_1,-1.05/\cdots,-.35/b_{24},.35/b_{25},1.05/\cdots,1.75/b_{32}} {
  \node[byte] at (\x,4.20) {$\v$};
}
\draw[gold,line width=.8pt] (0,3.91) -- (0,4.49);
\draw[flow] (-1.05,3.91) -- (-1.30,3.16);
\draw[flow] (1.05,3.91) -- (1.30,3.16);
\node[stripe] at (-1.30,2.70)
  {$S_1$: $24$ bytes\\[1mm]$b_1,\ldots,b_{24}$};
\node[stripe] at (1.30,2.70)
  {$S_2$: $8$ bytes\\[1mm]$b_{25},\ldots,b_{32}$};
\draw[flow] (-1.30,2.23) -- (-1.30,1.39)
  node[midway,left,font=\tiny] {$\mathsf{RS}_{24\to70}$};
\draw[flow] (1.30,2.23) -- (1.30,1.39)
  node[midway,right,font=\tiny] {$\mathsf{RS}_{8\to70}$};
\node[code] at (-1.30,.88)
  {$c(S_1)$\\[1mm]$70$ bytes};
\node[code] at (1.30,.88)
  {$c(S_2)$\\[1mm]$70$ bytes};

% A common assignment rule applies to both codewords.
\draw (-1.30,.36) -- (-1.30,.08) -- (1.30,.08) -- (1.30,.36);
\draw[flow] (-1.30,.08) -- (-1.30,-.55);
\draw[flow] (0,.08) -- (0,-.55);
\draw[flow] (1.30,.08) -- (1.30,-.55);
\node[party] at (-1.30,-.87) {$p_1$};
\node at (0,-.87) {$\cdots$};
\node[party] at (1.30,-.87) {$p_{70}$};
\node[anchor=north,align=center,text width=5.1cm,font=\tiny]
  at (0,-1.34)
  {Each $p_j$ authenticates one byte from each codeword:\\[1mm]
   $c(S_1)\mid_j\ \parallel\ c(S_2)\mid_j$. Thus $d=2$.};
\end{tikzpicture}

%% file: det-simple-large.tex
\subsection{The Cohort Deterministic Construction}
\label{sec:det-single}

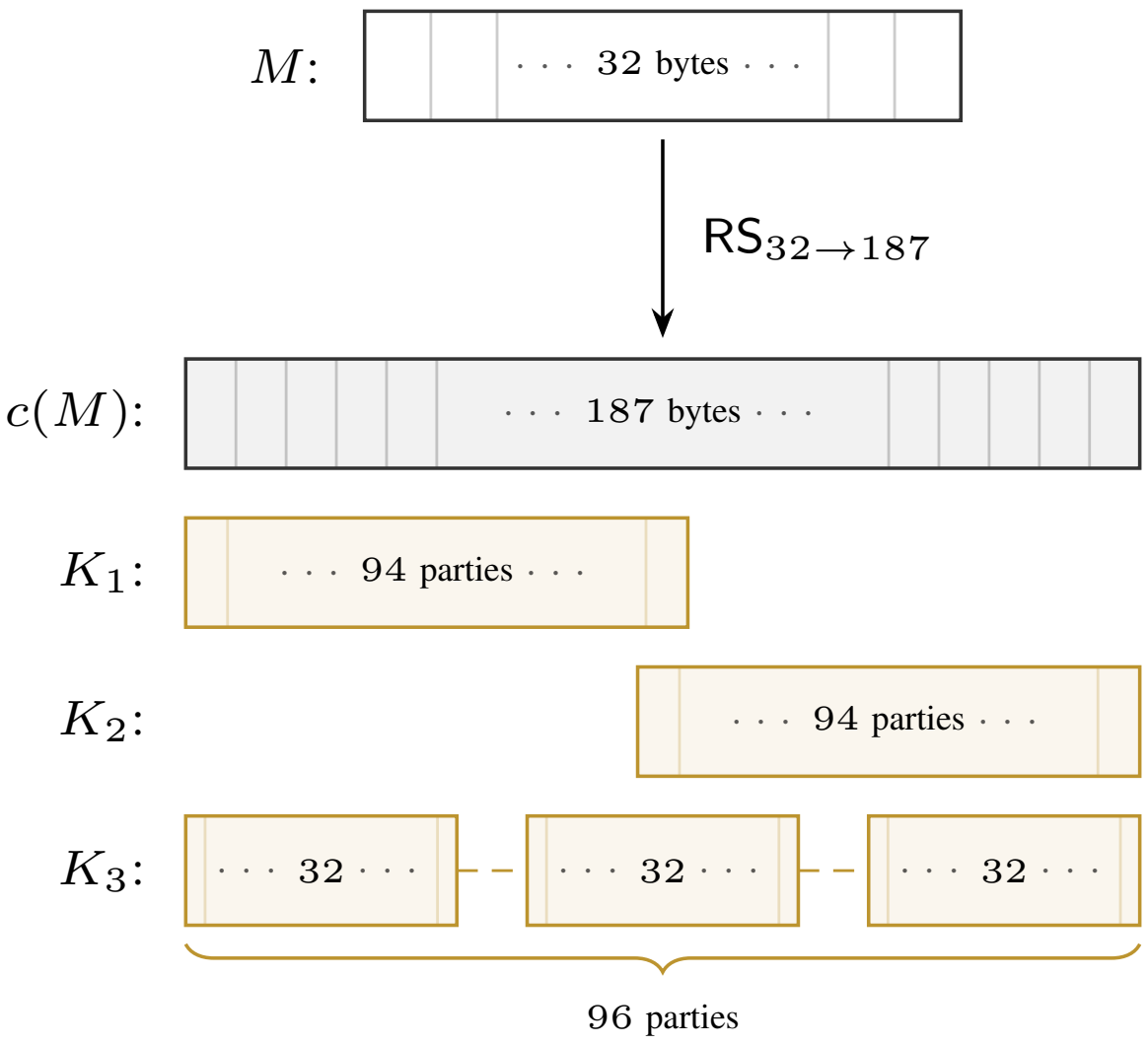
\begin{figure}
    \centering
    \resizebox{0.98\linewidth}{!}{%
        \input{images/quasi-cohort-figure-v2}
    }
    \caption{Assignment for $n \geq 94$ via cohort partitioning.}
    \label{fig:quasi-cohor}
\end{figure}
We proceed with a formal description of our medium-to-large system construction, i.e., $n \geq 94$.

Represent an $m$-byte statement as $M\in\mathcal{A}^{m}$. 
Let $K=\lfloor n/94\rfloor$. Choose a codeword length
$m\leq\hat{m}\leq187$ such that $n\leq K\hat{m}$,
and assume $f+1>(m-1)K$.

Encode $M$ using the length-$\hat m$, dimension-$m$
Reed--Solomon code $c(\cdot)$ described in
\Cref{sec:det-prelims}. Its minimum distance is $\dmin=\hat m-m+1$.

Partition the parties into $K$ nonempty cohorts
$G_1,\ldots,G_K$, each containing at most $\hat m$ parties; $\Gamma_i$ maps party $i$ to a cohort $G$.
The partition and mappings are public and fixed during setup.
Party $p_i \in G$ is assigned a coordinate $t_i \in [\hat m]$, distinct
within its cohort, and authenticates the single byte
\[
  a_i(M) \coloneqq c(M)|_{t_i}
\]
using QOTS.

Because each coordinate is assigned to at most one party per
cohort, it is assigned to at most $K$ parties overall.
Consequently, any set $H$ of $f+1$ parties collectively covers
at least
\[
|U(H)|
\geq
\left\lceil\frac{f+1}{K}\right\rceil
\geq m
\]
distinct coordinates. It therefore leaves at most
\[
|E(H)|
\leq\hat m-m
=\dmin-1
\]
coordinates unauthenticated, satisfying the honest-party
coverage requirement.
Two codewords agreeing on the covered coordinates can differ
only at these holes, fewer than their minimum distance.
Thus, the covered coordinates uniquely determine the codeword
and, by injectivity of the encoding, the statement.

For $m=32$ and $f=\lfloor(n-1)/3\rfloor$, choosing $\hat m=\min\{n,187\}$
satisfies the parameter requirement for every $n\geq94$.
Indeed, with $K=\lfloor n/94\rfloor$, we have $n>93K$ and hence
\[
f+1=\left\lceil\frac{n}{3}\right\rceil>31K.
\]
The codeword length is therefore bounded by $187$ bytes,
independently of the number of parties, while each party
authenticates exactly one byte.

Cohorts allow the same bounded-length codeword to serve
arbitrarily large systems. Expanding directly to length $n$
would eventually exceed the lengths supported by Reed--Solomon
encoding over the byte alphabet, requiring larger symbols.
The cohort assignment preserves byte-sized symbols and a
bounded expansion factor $\hat m/m$, without increasing the
number of bytes authenticated by each party.

The API is the same as for small systems, with two changes.
At $\textsf{qSetup}$, set $d=1$ and fix the public cohort assignment
$\Gamma$. At $\textsf{qShareSign}$, $\Gamma$ identifies the cohort $G_i$
containing party $p_i$ and its assigned coordinate $t_i$.

Party $p_i$ then authenticates the single byte $c(M)|_{t_i}$ using QOTS. Key generation, combination, and verification
remain unchanged, with verification using the same assignment
to determine each party's authenticated byte.

% %%%%%%%%%
% We can show that this assignment achieves the intended coverage, as before preventing the adversary from corrupting the attestation. 

% We create $K= \lfloor n/94 \rfloor$ cohorts that are assigned specific segments of the encoded message $c(M)$, with the crucial property that no more than $K$ parties sign any given byte. Consequently, any $h = f+1$ honest contributors cover at least $\lceil h/K \rceil$ distinct bytes. Since $K \leq n/94$, this coverage is lower-bounded by  $\lceil 94 \cdot h/n \rceil$, which is $32$. For the given construction, no two encodings of distinct messages can agree on more than 31 bytes. Thus, any collection of $h$ honest parties, for any $n > 94$, uniquely defines the encoded message, enabling the detection of any corruptions. 

%% file: images/quasi-cohort-figure-v2.tex
\centering
\begin{tikzpicture}[
  x=1cm,y=1cm,
  every node/.style={font=\scriptsize},
  flow/.style={-{Stealth[length=1.5mm]},line width=.5pt}
]

% Dimensions
\def\W{4.8}

\pgfmathsetmacro{\halfW}{\W/2}
\pgfmathsetmacro{\cellW}{\W/19}
\pgfmathsetmacro{\cohortW}{10*\cellW}
\pgfmathsetmacro{\splitW}{5.4*\cellW}

% Border colors
\colorlet{byteborder}{black!80}
\colorlet{cohortborder}{gold}

% Schematic segmented block
% #1 = border color
% #2 = fill color
% #3 = left edge
% #4 = right edge
% #5 = vertical center
% #6 = schematic cell density
% #7 = number of visible divisions on each side
% #8 = label

\def\cellblock#1#2#3#4#5#6#7#8{
  % Outer rectangle
  \draw[draw=#1,fill=#2,line width=.5pt]
    ({#3},{#5-.275})
    rectangle
    ({#4},{#5+.275});

  % Subtle internal cell divisions
  \foreach \i in {1,...,#7}{
    \pgfmathsetmacro{\leftcell}
      {(#3)+((#4)-(#3))*\i/#6}
    \pgfmathsetmacro{\rightcell}
      {(#4)-((#4)-(#3))*\i/#6}

    \draw[draw=#1,draw opacity=.25,line width=.4pt]
      (\leftcell,{#5-.275}) --
      (\leftcell,{#5+.275});

    \draw[draw=#1,draw opacity=.25,line width=.4pt]
      (\rightcell,{#5-.275}) --
      (\rightcell,{#5+.275});
  }

  % Centered label
  \node[font=\tiny,inner sep=0pt] (blocklabel)
    at ({((#3)+(#4))/2},#5) {#8};

  % Ellipsis before the label
  \node[font=\tiny,inner sep=0pt,
        text opacity=.65,anchor=east]
    at ([xshift=-1pt]blocklabel.west)
    {$\cdots$};

  % Ellipsis after the label
  \node[font=\tiny,inner sep=0pt,
        text opacity=.65,anchor=west]
    at ([xshift=1pt]blocklabel.east)
    {$\cdots$};
}

% Original message
\node[anchor=east] at (0.8,3.10) {$M$:};

\cellblock{byteborder}{white}
  {0.9}{3.9}{3.10}{9}{2}{$32$ bytes}

% Reed--Solomon encoding
\draw[flow] (\halfW,2.73) -- (\halfW,1.73)
  node[midway,right=2pt,font=\scriptsize]
  {$\mathsf{RS}_{32\to187}$};

% Encoded message
\node[anchor=east] at (-0.08,1.35) {$c(M)$:};

\cellblock{byteborder}{black!5}
  {0}{\W}{1.35}{19}{5}{$187$ bytes}

% Cohort K_1: left-aligned
\node[anchor=east] at (-0.08,0.55) {$K_1$:};

\cellblock{cohortborder}{gold!8}
  {0}{\cohortW}{0.55}{12}{1}{$94$ parties}

% Cohort K_2: right-aligned, overlapping K_1
\node[anchor=east] at (-0.08,-0.20) {$K_2$:};

\cellblock{cohortborder}{gold!8}
  {\W-\cohortW}{\W}{-0.20}{12}{1}{$94$ parties}

% Cohort K_3: three discontinuous segments
\node[anchor=east] at (-0.08,-0.95) {$K_3$:};

% Left segment
\cellblock{cohortborder}{gold!8}
  {0}{\splitW}{-0.95}{14}{1}{$32$}

% Middle segment
\cellblock{cohortborder}{gold!8}
  {\halfW-\splitW/2}
  {\halfW+\splitW/2}{-0.95}{14}{1}{$32$}

% Right segment
\cellblock{cohortborder}{gold!8}
  {\W-\splitW}{\W}{-0.95}{14}{1}{$32$}

% Dashed connections between K_3 segments
\draw[draw=gold,densely dashed,line width=.4pt]
  (\splitW,-0.95) --
  ({\halfW-\splitW/2},-0.95);

\draw[draw=gold,densely dashed,line width=.4pt]
  ({\halfW+\splitW/2},-0.95) --
  ({\W-\splitW},-0.95);

% Brace indicating the total size of K_3
\draw[draw=gold,line width=.5pt,
      decorate,
      decoration={brace,mirror,amplitude=4pt}]
  (0,-1.32) -- (\W,-1.32)
  node[midway,below=5pt,font=\tiny,text=black]
  {$96$ parties};

\end{tikzpicture}

%% file: det-correctness.tex
% ..............
\section{Correctness and Security}

Correctness and security are argued jointly for both schemes.
In particular, the unforgeability theorem applies to any construction using the
authentication API above whose injective encodings and coordinate
assignments satisfy the \textit{honest-party coverage} requirement defined below.
For every construction instance, it therefore suffices
to establish this requirement.

\begin{theorem}[Validity]
\label{thm:validity}
For every $M\in\mathcal{M}$ and every set $S\subseteq[n]$
of $2f+1$ honest parties, let
\[
\sigma_i\leftarrow
\textsf{qShareSign}(\mathsf{pp},\mathsf{sk}_i,M)
\qquad\text{for each }i\in S.
\]
Then $\textsf{qCombine}$ outputs a qAttest $\sigma$ satisfying
\[
\textsf{qVerify}(\mathsf{pp},\mathsf{VK},M,\sigma)=1
\]
with probability $1$.
\end{theorem}

\begin{proof}
By correctness of QOTS, each $\sigma_i$ verifies on $a_i(M)$.
Since $S$ contains $2f+1$ distinct registered parties,
all checks in $\textsf{qCombine}$ and $\textsf{qVerify}$ pass.
\end{proof}

\begin{definition}[Honest-party coverage requirement]
\label{def:honest-coverage}
For each codeword used to encode the statement, every set of
$f+1$ honest parties must collectively leave at most
$\dmin-1$ codeword coordinates unauthenticated.
Here, $\dmin$ denotes the minimum distance of the corresponding
encoding. When stripes are encoded separately, the requirement
applies to each encoded stripe.

More precisely, let $U_\ell(H)$ be the coordinates assigned to
parties in $H$ within encoded stripe $\ell$, and let
$E_\ell(H)$ be the remaining coordinates. The requirement is
\[
|H|=f+1
\quad\Longrightarrow\quad
|E_\ell(H)|<D_{min,\ell}
\]
An encoding of the entire statement as a single codeword is
the special case of one stripe.
\end{definition}

\begin{lemma}[Coverage of the striped construction]	\label[lemma]{lem:striped-coverage}
The striped deterministic construction satisfies the honest-party
coverage requirement of \Cref{def:honest-coverage}.
\end{lemma}

\begin{proof}
Fix any set $H$ of $f+1$ honest parties.
Each party is assigned its own coordinate in every encoded stripe,
so $|U_\ell(H)|=f+1$ and
\[
|E_\ell(H)|=n-f-1.
\]
Stripe $\ell$ has length $k_\ell\leq f+1$ and is encoded using
a length-$n$ Reed--Solomon code with minimum distance
$D_{min,\ell}=n-k_\ell+1$. Consequently,
\[
|E_\ell(H)|
=n-f-1
<n-k_\ell+1
=D_{min,\ell}.
\]
This holds for every stripe, establishing the requirement.
\end{proof}

% .....

\begin{lemma}[Coverage of the cohort construction] \label[lemma]{lem:cohort-coverage}
If $f+1>(m-1)K$, the cohort construction
satisfies \Cref{def:honest-coverage}.
\end{lemma}

\begin{proof}
Let $K$ be the number of cohorts, and
fix any set $H$ of $f+1$ honest parties.
Each coordinate is assigned to at most one party per cohort,
and therefore to at most $K$ parties overall.
Consequently, the coordinates authenticated by $H$ satisfy
\[
|U(H)|
\geq
\left\lceil\frac{f+1}{K}\right\rceil
\geq m.
\]
Thus, the number of unauthenticated coordinates is
\[
|E(H)|
=\hat m-|U(H)|
\leq\hat m-m
=\dmin-1,
\]
where $\dmin=\hat m-m+1$ is the minimum distance of the
Reed--Solomon encoding. This establishes honest-party coverage.
\end{proof}
% .....

\begin{theorem}[Weak-$f$-unforgeability under honest-party coverage]\label[theorem]{thm:unforge-hpc}
Suppose the construction satisfies the honest-party coverage
requirement of \Cref{def:honest-coverage}.
In a context where honest parties contribute only on the
pre-validated statement $M$, an adversary controlling at most
$f$ parties cannot produce an accepted qAttest for $M'\neq M$,
except with the probability of breaking the underlying QOTS
authentication.
\end{theorem}

\begin{proof}
Suppose an adversary produces an accepted qAttest for $M'$.
The qAttest contains contributions attributed to $2f+1$
distinct registered parties, including at least $f+1$ honest
parties. Choose a set $H$ of $f+1$ such honest parties.

Unless QOTS authentication is broken, each accepted contribution
attributed to an honest party authenticates the same selected
word as that party's contribution on $M$.
An accepted contribution attributed to an honest party that
never contributed in this context would itself constitute
an authentication forgery.

For each encoded stripe $\ell$, let $C_\ell(M)$ and $C_\ell(M')$
denote its codewords under the two statements.
Since verification checks each share against the claimed
statement's assigned coordinates, acceptance implies
\[
C_\ell(M)|_{U_\ell(H)}
=
C_\ell(M')|_{U_\ell(H)}.
\]
These codewords can therefore differ only at unauthenticated
coordinates. By honest-party coverage,
\[
\operatorname{dist}_{\mathrm H}
\bigl(C_\ell(M),C_\ell(M')\bigr)
\leq |E_\ell(H)|
<D_{min,\ell}.
\]
Distinct codewords have distance at least $D_{min,\ell}$,
so $C_\ell(M)=C_\ell(M')$ for every stripe $\ell$.
By injectivity of the encodings, $M=M'$.

Thus, an accepted qAttest for $M'\neq M$ implies a successful
attack on the underlying QOTS authentication.
\end{proof}

\begin{theorem}[Weak-$f$-unforgeability]
\label{thm:unforge}
The striped and cohort constructions of \Cref{sec:det-exclusive} and \Cref{sec:det-single}
are weakly $f$-unforgeable: in a context where honest parties contribute
only on the pre-validated statement $M$, an adversary controlling at most
$f$ parties cannot produce an accepted qAttest for $M'\neq M$, except
with the probability of breaking the underlying QOTS authentication.
\end{theorem}

\begin{proof}
    This is a corollary of \Cref{thm:unforge-hpc} coupled with the relevant
    coverage lemma (either \Cref{lem:striped-coverage} or
    \Cref{lem:cohort-coverage}).
\end{proof}

%% file: det-had-ben.tex
\section{Deterministic Construction with a Small Codeword}
\label{sec:det-had}

%\ben{This rewrite of the section replaces my inline comments and the long comment block. (1)~The correction is that coverage needs at most $2e$ holes, whereas the text said $2e+1$. (2)~The new coverage proof only needs any three levels to be jointly uniform, so the labels need not form a full tree. This gives two parity symbols with $243$ parties, or any $217\le n\le243$, instead of $3^{12}$, while the tree stays as the first example. (3)~The new lower bound in \Cref{lem:counting} shows that with $d\le13$, two parity symbols are necessary. The name remains to be decided, and I suggest dropping ``Hadamard'' because the paragraph after \Cref{thm:small-coverage} shows that pairwise uniformity is not enough. The introduction and the captions of \Cref{fig:ternary-hadamard,tab:table-had} would change with it.}\alex{How about a \emph{ternary orthogonal-array assignment} (specifying strength three when relevant). This is apparently the concrete term. Can update Construction~3 in the Introduction to ``ternary orthogonal-array assignment'', and use ``tree-label assignment'' consistently in the graphic header as well as the table header/caption.} \DM{Hadamard is gone. I believe the section is fine now?}

This section develops a variant in the QUASI family that keeps the codeword short. Encode an $m$-byte statement $M\in\mathcal{A}^{m}$ using the length-$\hat m$, dimension-$m$ Reed--Solomon code $c(\cdot)$ described in \Cref{sec:det-prelims}. The resulting codeword has length \(\hat m=m+2e\) and minimum distance \(D_{\min}=\hat m-m+1=2e+1\) for a small $e$. The main benefit is less work for codeword generation during both qShare generation and qAttest verification. The price is a larger contribution: each party authenticates about a third of the codeword. Specifically, party $p_i$ authenticates the $d$-byte word $a_i(M)$ consisting of its assigned symbols from $c(M)$, in a fixed public order.

Recall that for a set $H$ of parties, we use $E(H)\subseteq[\hat m]$ to denote the coordinates selected by no party in $H$, the \emph{holes} of $H$. Since distinct codewords differ in at least $\dmin=2e+1$ coordinates, the honest-party coverage requirement of \Cref{def:honest-coverage} becomes
\begin{equation*}
\label{eq:small-coverage}
|E(H)|\leq2e \ \ \text{for every }H\subseteq[n]\text{ s.t. }|H|=f+1.
\end{equation*}

In the assignment below, the holes of any such $H$ lie in at most two of $3L$ groups of coordinates, where $L$ is an assignment parameter. Consequently, the redundancy needed to satisfy $|E(H)|\leq2e$ decreases as $L$ grows. For a $256$-bit statement ($m=32$), two parity bytes ($e=1$, $\hat m=34$) suffice for any $217\leq n\leq243$.

\subsection{Labels and Cohorts}
\label{sec:small-labels}

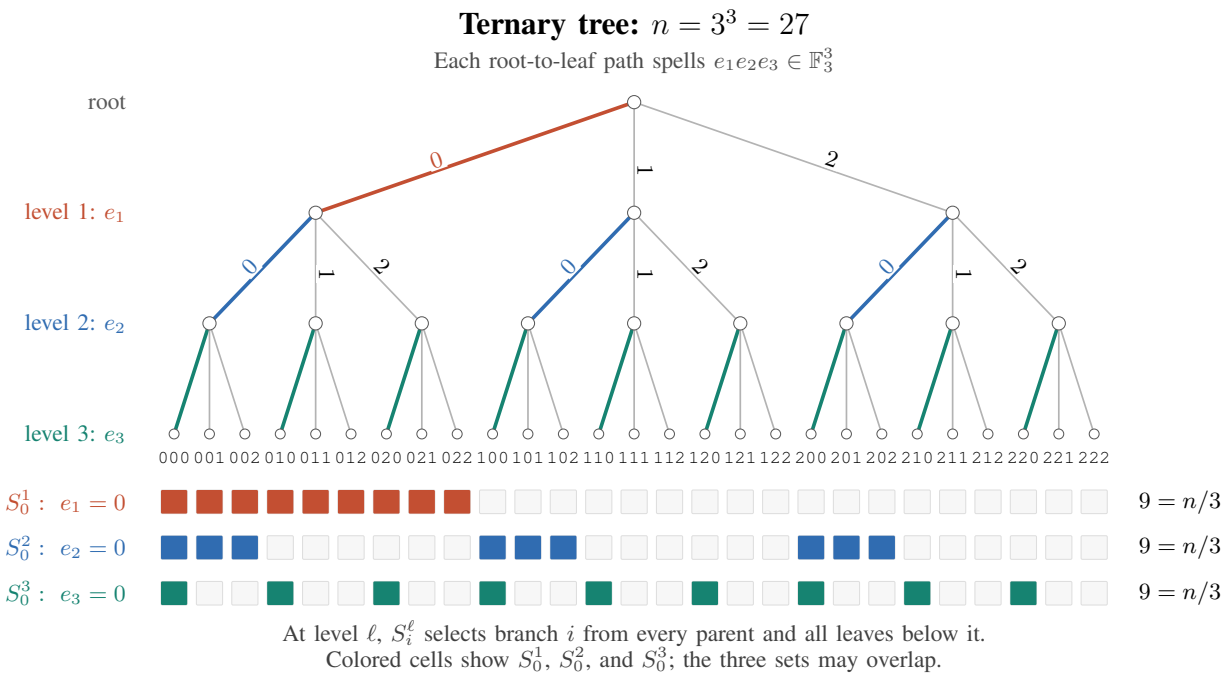
\begin{figure}[h]
\centering
\resizebox{\linewidth}{!}{%
\input{images/ternary_hadamard}
}
\caption{The tree label assignment for $n=27$.}
\label{fig:ternary-hadamard}
\end{figure}

Given parameters $r\ge3$ and $L\ge3$, let $n_0\coloneqq3^r$. We identify every party by a \emph{label} $x=(x_1,\ldots,x_r)\in\mathbb F_3^r$, giving $n_0$ labels. We also assume that $n=n_0$ (until \Cref{thm:small-coverage}), so that every label identifies exactly one party. \Cref{fig:ternary-hadamard} demonstrates the described construction for $r=L$.

Fix vectors $v_1,\ldots,v_L\in\mathbb F_3^r$ such that any three of them are linearly independent over~$\mathbb F_3$. Level $\ell\in[L]$ assigns the ternary digit: 
\[ z_\ell(x) \coloneqq \langle v_\ell,x\rangle = \sum_{s=1}^{r}v_{\ell,s}\,x_s\bmod3, \]
 to the party with label $x$ and hence splits the parties into three \emph{cohorts} defined as $S^\ell_j \coloneqq \{x\in\mathbb F_3^r:z_\ell(x)=j\}$ for $j\in\{0,1,2\}$. At each level, the three cohorts partition the parties. The vectors $v_\ell$ are public and fixed, so the assignment is fully deterministic.

\begin{lemma}
\label[lemma]{lem:uniform}
Let $t\in\{1,2,3\}$. For distinct levels $\ell_1,\ldots,\ell_t$ and any digits $j_1,\ldots,j_t$, exactly $n_0/3^t$ labels $x$ satisfy $z_{\ell_s}(x)=j_s$ for all $s\in[t]$. In particular, each cohort contains $n_0/3$ parties, two cohorts from different levels share $n_0/9$ parties, and three cohorts from three different levels share $n_0/27$ parties.
\end{lemma}
\begin{proof}
Since $v_{\ell_1},\ldots,v_{\ell_t}$ are linearly independent, the system of $t$ linear equations $\langle v_{\ell_s},x\rangle=j_s$ for $s\in[t]$ over $\mathbb F_3$ is solvable for every choice of $j_1,\ldots,j_t$. The linear system has $r-t$ free variables, so exactly $3^{r-t}=n_0/3^t$ labels satisfy all $t$ conditions. \end{proof}

Equivalently, the $n_0\times L$ array with entries $z_\ell(x)$ is an orthogonal array of strength three~\cite{hedayat1999oa}, meaning that every three columns contain each of the $27$ digit triples equally often. We use two choices of the vectors~$v_\ell$.

\paragraph{\textbf{Tree labels ($L=r$)}}
Let $v_\ell$ be the $\ell$-th unit vector, such that $z_\ell(x)=x_\ell$. The parties will correspond to the leaves of a complete ternary tree of depth $L$, with edges labeled $0$, $1$, and $2$. Each party's label $x = (x_1, \dots, x_L )$ is the sequence of edge labels on the path from the root to its leaf, with $x_\ell$ corresponding to the edge chosen at level $\ell$. Thus $S^\ell_j$ contains exactly the leaves whose path takes edge $j$ at level $\ell$. We can demonstrate the labels using \Cref{fig:ternary-hadamard}, which illustrates the tree for $n=27$. Tree labels need $n_0=3^L$ parties to support $L$ levels.

\paragraph{\textbf{Compact labels ($L\le2^{r-1}$)}}
Let $v_\ell=(1,b_\ell)$ for distinct binary vectors $b_1,\ldots,b_L\in\{0,1\}^{r-1}$. By \Cref{lem:binary-vectors}, any three of these vectors are linearly independent. Compact labels support $L$ levels with only $n_0=3^r$ parties, where $r=1+\lceil\log_2L\rceil$.

\begin{lemma}
\label[lemma]{lem:binary-vectors}  
Any three distinct vectors of the form $(1,b)$ with $b\in\{0,1\}^{r-1}$ are linearly independent over~$\mathbb F_3$.
\end{lemma}

\begin{proof}
Let $(1,b)$, $(1,b')$, and $(1,b'')$ be distinct, and for the sake of contradiction suppose that $\alpha\,(1,b)+\beta\,(1,b')+\gamma\,(1,b'')=0$ with $\alpha,\beta,\gamma\in\mathbb F_3$ not all zero. No coefficient is zero, since otherwise the other two vectors would be equal, which is not possible as they are distinct by construction. The first coordinate gives $\alpha+\beta+\gamma=0$, and since three nonzero elements of $\mathbb F_3$ sum to zero only if they are all equal, we may scale to $\alpha=\beta=\gamma=1$. Every other coordinate $s$ then gives $b_s+b'_s+b''_s\equiv0\pmod3$. Three bits sum to a multiple of three only if they are all equal, so $b=b'=b''$, leading to a contradiction.
\end{proof}

\subsection{Assignment}

Assign consecutive codeword coordinates to the three cohorts of a level, rotating through the levels. For coordinate $k\in[\hat m]$, define 
\[ j(k)=(k-1)\bmod3, \  \ell(k)=1+ \left( \left\lfloor\frac{k-1}{3}\right\rfloor\bmod L \right) \]
and assign $k$ to cohort $S^{\ell(k)}_{j(k)}$. Let $ G^\ell_j \coloneqq \{k\in[\hat m]:\ell(k)=\ell,\ j(k)=j\}$denote the group of coordinates assigned to cohort $S^\ell_j$. The $3L$ groups partition $[\hat m]$, and each has size at most $ a\coloneqq \left\lceil\nicefrac{\hat m}{3L}\right\rceil$.

Let $x_i$ denote the label of party $p_i$. Party $p_i$ authenticates the coordinates of the cohorts that it belongs to, which form the set $ A_i \coloneqq \{k\in[\hat m]:z_{\ell(k)}(x_i)=j(k)\}$.
Each party is assigned exactly one coordinate from every complete triplet $\{3s+1,3s+2,3s+3\}$ and at most one from the final incomplete triplet. Consequently, $|A_i|\in\{\lfloor\hat m/3\rfloor,\lceil\hat m/3\rceil\}$.

\begin{figure}[t]
  \centering
  \input{images/table-had-v2}
  \caption{QUASI scheme with tree labels.}
  \label{fig:quasi-hadamard}
\end{figure}
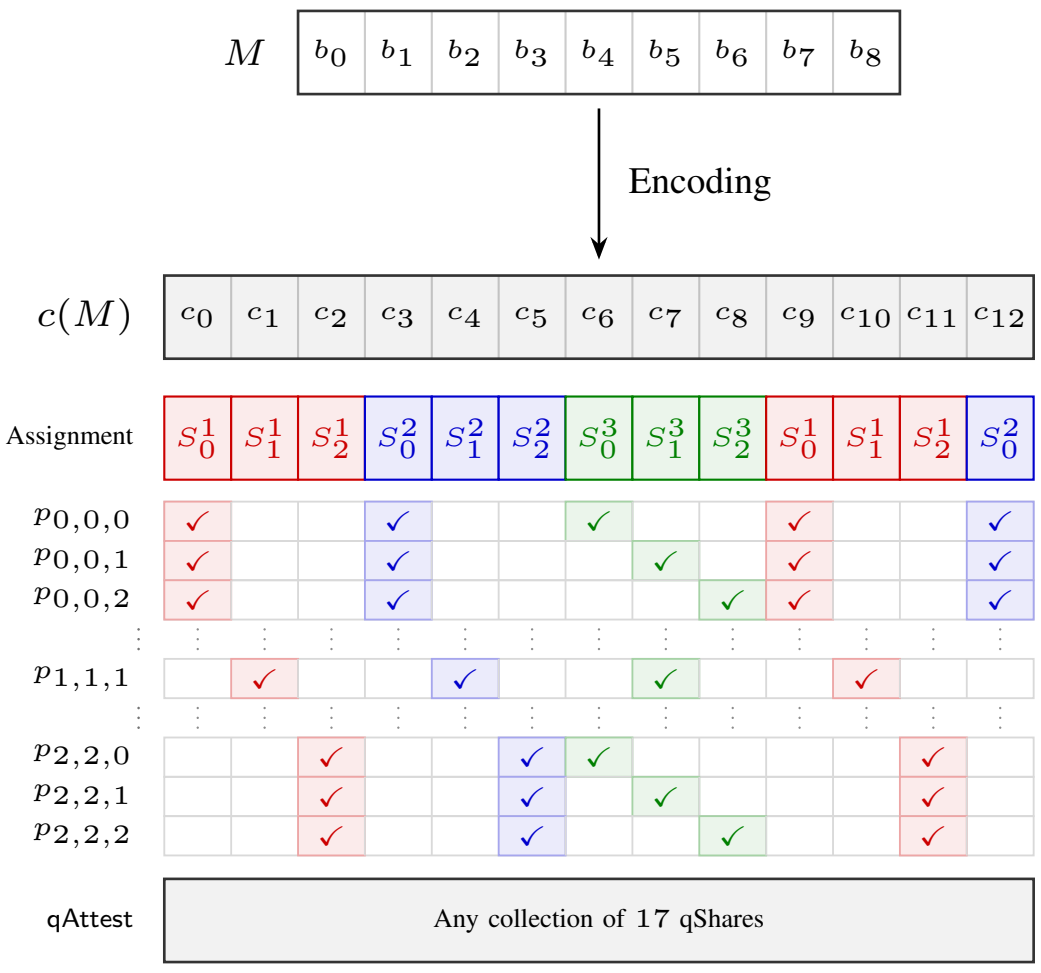

Set $d=\lceil\hat m/3\rceil$. Enumerate $A_i$ in increasing order as $t_{i,1},\ldots,t_{i,d_i}$, where $d_i=|A_i|$, and define
\[ a_i(u)= \begin{cases} t_{i,u}, & 1\leq u\leq d_i,\\ t_{i,1}, & d_i<u\leq d. \end{cases} \]
%Repeating an assigned coordinate when $d_i<d$ gives a fixed length mapping compatible with the generic API, without changing coverage. 
All key generation, contribution, combination, and verification procedures are otherwise unchanged. 
~\Cref{fig:quasi-hadamard} illustrates the assignment with tree labels for $n=27$.

\subsection{Coverage}

A set $H$ of parties leaves the group $G^\ell_j$ uncovered exactly when no member of $H$ belongs to the cohort $S^\ell_j$. We then say that $H$ \emph{avoids} $S^\ell_j$. The holes of $H$ are the coordinates of the cohorts that $H$ avoids. It therefore suffices to bound the number of cohorts that $f+1$ parties can avoid.

\begin{lemma}
\label[lemma]{lem:three-cohorts}
Any three distinct cohorts together contain at least $19n_0/27$ parties. Consequently, every set of more than $8n_0/27$ parties avoids at most two cohorts.
\end{lemma}

\begin{proof}
We can apply results of \Cref{lem:uniform} to prove this statement. If the three cohorts belong to one level, they contain all $n_0$ parties. If two belong to one level and the third to another level, the first two are disjoint and each shares $n_0/9$ parties with the third. Their union has size
\[ \frac{2n_0}{3}+\frac{n_0}{3}-\frac{2n_0}{9}=\frac{7n_0}{9}. \]
If the three cohorts belong to three different levels, inclusion exclusion gives a union of size
\[ 3\cdot\frac{n_0}{3}-3\cdot\frac{n_0}{9}+\frac{n_0}{27} =\frac{19n_0}{27}. \]
In every case, at most $8n_0/27$ parties lie outside the union, and a set that avoids all three cohorts lies outside the union.
\end{proof}

\begin{theorem}
\label[theorem]{thm:small-coverage}
 Let $n\le n_0$ parties hold distinct labels, as well as let $f$ satisfy $n\ge3f+1$ and $f+1>8n_0/27$. Choose
 $e=\left\lceil\frac{m}{3L-2}\right\rceil$, $\hat m=m+2e,$ $ d=\left\lceil\frac{\hat m}{3}\right\rceil$. Assume $\hat m\le256$, so that the Reed-Solomon code exists over $\mathbb F_{256}$. Then every set of $f+1$ parties leaves at most $2e$ holes, so $|E(H)|\leq2e$ holds.

The conditions on $n$ and $f$ hold for $n=n_0$ with $f=n_0/3-1$. More generally, they hold for every $n$ with $8n_0/9<n\le n_0$ and $f=\lfloor(n-1)/3\rfloor$, whichever $n$ labels are in use.
\end{theorem}

\begin{proof}
Let $H$ be a set of $f+1$ parties. Since \Cref{lem:three-cohorts} counts labels, it applies to $H$ even when only $n<n_0$ labels are in use, and therefore $H$ avoids at most two cohorts. Its holes therefore lie in at most two coordinate groups, and: \[ |E(H)|\le2a = 2\left\lceil\frac{\hat m}{3L}\right\rceil. \]
To check that $a\le e$, substitute $\hat m=m+2e$ and observe that the condition $\lceil(m+2e)/(3L)\rceil\le e$ is equivalent to $m+2e\le3Le$, that is, to $(3L-2)e\ge m$, which holds by the choice of~$e$.

For the last claim, $n>8n_0/9$ gives $n-1\ge8n_0/9$. Since $8n_0/27$ is an integer, $f=\lfloor(n-1)/3\rfloor\ge8n_0/27$, and hence $f+1>8n_0/27$.
\end{proof}

Validity follows from QOTS correctness. The bound \(|E(H)|\le2e\) establishes the coverage requirement of \Cref{def:honest-coverage}, so weak-\(f\)-unforgeability follows from \Cref{thm:unforge-hpc}.

Crucially, pairwise uniformity of the levels would not suffice for \Cref{lem:three-cohorts}. Suppose that three levels had the digits $x_1$, $x_2$, and $x_1+x_2$. The cohorts $\{x_1=0\}$, $\{x_2=0\}$, and $\{x_1+x_2=1\}$ have no party in common, so by inclusion exclusion their union contains only $2n_0/3$ parties. The remaining $n_0/3=f+1$ parties avoid all three cohorts.

\paragraph{\textbf{The redundancy is tight}} To see that no shorter codeword works with this layout for $n=n_0$, consider a codeword of length $\hat m=m+p$ with $p$ parity symbols, and write $\hat m=3Lq+\rho$ with $0\le\rho<3L$. Then $\rho$ of the groups have $q+1$ coordinates and the others have~$q$. A set of $n_0/3$ parties avoids at most two cohorts, by \Cref{lem:three-cohorts}. Conversely, any two cohorts together contain at most $2n_0/3$ parties, by \Cref{lem:uniform}, so some set of $n_0/3$ parties avoids both. The largest number of holes is therefore exactly the size of the two largest groups, which is $2q+\min\{\rho,2\}$.

This is at most $p$ only if $p\ge2\lceil m/(3L-2)\rceil$. Indeed, $2q+\min\{\rho,2\}\le p$ implies $m=3Lq+\rho-p\le(3L-2)\lfloor p/2\rfloor$, as one checks separately for $\rho=0$, $\rho=1$, and $\rho\ge2$, so a shorter codeword requires more levels, not a sharper analysis.

\subsection{Concrete Parameters}

The codeword stretch is $\hat m/m$, and each qShare authenticates $d=\lceil\hat m/3\rceil$ symbols. Before repetition to obtain fixed length mappings, the mean number of distinct coordinates per party is $\bar d=\hat m/3$ when $n=n_0$. The reduction in authenticated symbols relative to the full statement is $m/d$. 

For a $256$ bit statement represented by $m=32$ eight bit symbols, we obtain the following parameters. Tree labels use $L=r$ levels, and compact labels use $L=\min\{2^{r-1},12\}$. Each row applies to every $n$ with $8n_0/9<n\le n_0$. We present the collection of possible parameters in the table below: 

\vspace{3pt}

\begin{center}
\begingroup
\small
\renewcommand{\arraystretch}{1.25}
\setlength{\tabcolsep}{4pt}
\begin{tabular}{r|rrr|rrrr}
\hline
& \multicolumn{3}{c|}{Tree labels} & \multicolumn{4}{c}{Compact labels}\\
$n_0=3^r$ & $e$ & $\hat m$ & $d$ & $L$ & $e$ & $\hat m$ & $d$\\
\hline
$3^3=27$            & $5$ & $42$ & $14$ & $4$  & $4$ & $40$ & $14$\\
$3^4=81$            & $4$ & $40$ & $14$ & $8$  & $2$ & $36$ & $12$\\
$3^5=243$           & $3$ & $38$ & $13$ & $12$ & $1$ & $34$ & $12$\\
$3^6=729$           & $2$ & $36$ & $12$ & $12$ & $1$ & $34$ & $12$\\
$3^{11}=177{,}147$  & $2$ & $36$ & $12$ & $12$ & $1$ & $34$ & $12$\\
$3^{12}=531{,}441$  & $1$ & $34$ & $12$ & $12$ & $1$ & $34$ & $12$\\
\hline
\end{tabular}
\endgroup
\end{center}

\vspace{3pt}

In general, $e=1$ suffices when $3L\geq m+2$, which for $m=32$ first occurs at $L=12$. Tree labels reach $L=12$ only with $n_0=3^{12}$, while compact labels reach it with $r=5$, that is, with $n_0=243$.

\paragraph{\textbf{Two parity symbols with $243$ parties}}
Take compact labels with $r=5$ and $L=12$, where $b_\ell$ is the four bit binary expansion of $\ell-1$. Then $n_0=243$, $e=1$, $\hat m=34$ $d=12$.
The $34$ coordinates lie in $34$ different groups, so each coordinate is authenticated by one cohort of $81$ parties. Of the $243$ parties, $81$ authenticate $12$ distinct coordinates and $162$ authenticate $11$. With all $243$ parties, $f=80$ and a qAttest contains $161$ qShares, at least $81$ of which are honest and avoid at most two cohorts, hence leaving at most two holes.

\paragraph{\textbf{Fewer parties}}
By \Cref{thm:small-coverage}, the same assignment serves any $217\le n\le243$ parties. For $n=217$, we have $f=72$, and a qAttest contains $145$ qShares, at least $73$ of them honest. Since $73>8\cdot243/27=72$, the honest qShares again leave at most two holes. Which labels remain unused does not affect coverage but does affect accountability, as discussed in~\Cref{sec:accountability}.
% TODO replace "Section~6" by \Cref{} with the label of the Accountability section.

% \input{images/table-had}

%New version by Maksym 

% \begin{figure}[t]
%   \centering
%   \input{images/table-had-v2}
%   \caption{QUASI scheme with tree labels.}
%   \label{fig:quasi-hadamard}
% \end{figure}

\subsection{Lower Bounds}
\label{tab:table-had}

To determine how much of this is forced, we use the following bound, which holds for every deterministic assignment and every code, not only for the layout above.

\begin{lemma}
\label[lemma]{lem:counting}
Consider a code of length $\hat m=m+p$ for statements of $m$ symbols, where $p\ge0$ is the number of parity symbols, and an assignment in which each of the $n$ parties authenticates at most $d$ distinct coordinates. If every set of $f+1$ parties authenticates at least $m$ distinct coordinates, then
\[ n\binom{\hat m-d}{p+1}\le f\binom{\hat m}{p+1}. \]
\end{lemma}

\begin{proof}
Count the pairs $(i,U)$ in which $U$ is a set of $p+1$ coordinates, none of which party $p_i$ authenticates. Each party leaves at least $\hat m-d$ coordinates unauthenticated, and hence belongs to at least $\binom{\hat m-d}{p+1}$ pairs. Each set $U$ belongs to at most $f$ pairs, because $f+1$ parties that all miss $U$ would together authenticate at most $\hat m-(p+1)=m-1$ coordinates. There are $\binom{\hat m}{p+1}$ sets $U$, which gives the bound.
\end{proof}

The hypothesis of \Cref{lem:counting} is necessary for unforgeability because fewer than $m$ coordinates do not determine a statement of $m$ symbols. If some $f+1$ parties authenticated fewer than $m$ coordinates, an adversary that corrupts $f$ other parties could combine the qShares of those $f+1$ parties on $M$ with $f$ qShares of its own into a qAttest for a different statement.

Since $n\ge3f+1$ implies $f/n<1/3$, \Cref{lem:counting} requires
\[ 3\binom{\hat m-d}{p+1}<\binom{\hat m}{p+1}. \]
For $m=32$, this yields the following.
\begin{itemize}
\item With no parity symbols ($\hat m=32$), we need $d\ge22$, because the bound reads $3(32-d)<32$.
\item With one parity symbol ($\hat m=33$), we need $d\ge14$, because $d=13$ gives $3\binom{20}{2}=570>528=\binom{33}{2}$.
\item With two parity symbols ($\hat m=34$), we need $d\ge11$, because $d=10$ gives $3\binom{24}{3}=6072>5984=\binom{34}{3}$.
\end{itemize}
Therefore, every assignment with $d\le13$ needs at least two parity symbols, and with two parity symbols it needs $d\ge11$. The instance with $243$ parties has two parity symbols and $d=12$, and no assignment with this contribution size can use fewer parity symbols, while its contribution is within one symbol of the smallest possible for a codeword of length~$34$.

Without parity symbols, the bound reads $d\ge m(n-f)/n$. For $n=3f+1$, this is $m(2f+1)/(3f+1)$, the contribution of the unencoded construction in the introduction. Up to rounding, that construction is therefore optimal among assignments that do not encode the statement.

%% file: images/ternary_hadamard.tex
% Requires tikz, amsmath, amssymb and \usetikzlibrary{calc}.
\begin{tikzpicture}[x=0.48cm,y=1cm,
  vertex/.style={circle,fill=white,draw=black!65,inner sep=1.8pt},
  branch/.style={draw=black!30,line width=0.65pt},
  every node/.style={font=\small}]
\definecolor{setone}{HTML}{C34F32}
\definecolor{settwo}{HTML}{306CB1}
\definecolor{setthree}{HTML}{168371}

\node[font=\large\bfseries] at (13,1.05)
  {Ternary tree: $n=3^3=27$};
\node[font=\small,text=black!70] at (13,0.57)
  {Each root-to-leaf path spells $e_1e_2e_3\in\mathbb F_3^3$};

% The leaves are in lexicographic order. A node is placed at the
% mean horizontal coordinate of the leaves below it.
\coordinate (root) at (13,0);
\foreach \a in {0,1,2}{
  \pgfmathtruncatemacro{\xa}{9*\a+4}
  \coordinate (v\a) at (\xa,-1.5);
  \draw[branch] (root)--(v\a)
    node[pos=.61,above,sloped,fill=white,inner sep=1pt] {$\a$};
  \ifnum\a=0
    \draw[setone,line width=1.4pt] (root)--(v\a);
    \path (root)--(v\a) node[pos=.61,above,sloped,fill=white,
       inner sep=1pt,text=setone] {$0$};
  \fi
  \foreach \b in {0,1,2}{
    \pgfmathtruncatemacro{\xb}{9*\a+3*\b+1}
    \coordinate (v\a\b) at (\xb,-3);
    \draw[branch] (v\a)--(v\a\b)
      node[pos=.55,above,sloped,fill=white,inner sep=1pt] {$\b$};
    \ifnum\b=0
      \draw[settwo,line width=1.4pt] (v\a)--(v\a\b);
      \path (v\a)--(v\a\b) node[pos=.55,above,sloped,fill=white,
         inner sep=1pt,text=settwo] {$0$};
    \fi
    \foreach \c in {0,1,2}{
      \pgfmathtruncatemacro{\xc}{9*\a+3*\b+\c}
      \coordinate (v\a\b\c) at (\xc,-4.5);
      \draw[branch] (v\a\b)--(v\a\b\c);
      \ifnum\c=0
        \draw[setthree,line width=1.4pt] (v\a\b)--(v\a\b\c);
      \fi
      \node[vertex,inner sep=1.35pt] at (v\a\b\c) {};
      \node[font=\ttfamily\scriptsize,anchor=north] at (\xc,-4.61)
        {\a\b\c};
      % The three rows show membership in the selected leaf sets.
      \foreach \row/\col in {1/setone,2/settwo,3/setthree}{
        \pgfmathsetmacro{\yy}{-4.8-.62*\row}
        \draw[black!13,fill=black!3,rounded corners=.5pt]
          (\xc-.37,\yy-.16) rectangle (\xc+.37,\yy+.16);
      }
      \ifnum\a=0
        \fill[setone,rounded corners=.5pt]
          (\xc-.37,-5.58) rectangle (\xc+.37,-5.26);
      \fi
      \ifnum\b=0
        \fill[settwo,rounded corners=.5pt]
          (\xc-.37,-6.20) rectangle (\xc+.37,-5.88);
      \fi
      \ifnum\c=0
        \fill[setthree,rounded corners=.5pt]
          (\xc-.37,-6.82) rectangle (\xc+.37,-6.50);
      \fi
    }
    \node[vertex] at (v\a\b) {};
  }
  \node[vertex] at (v\a) {};
}
\node[vertex] at (root) {};

\node[anchor=east,text=black!65] at (-1.1,0) {root};
\node[anchor=east,text=setone] at (-1.1,-1.5) {level 1: $e_1$};
\node[anchor=east,text=settwo] at (-1.1,-3) {level 2: $e_2$};
\node[anchor=east,text=setthree] at (-1.1,-4.5) {level 3: $e_3$};

\node[anchor=east,text=setone] at (-1.1,-5.42) {$S^{1}_0:\ e_1=0$};
\node[anchor=east,text=settwo] at (-1.1,-6.04) {$S^{2}_0:\ e_2=0$};
\node[anchor=east,text=setthree] at (-1.1,-6.66) {$S^{3}_0:\ e_3=0$};
\foreach \yy in {-5.42,-6.04,-6.66}{
  \node[anchor=west] at (27,\yy) {$9=n/3$};
}
\node[align=center,font=\small,text=black!75] at (13,-7.38)
  {At level $\ell$, $S^{\ell}_i$ selects branch $i$ from every parent and all leaves below it.\\
   Colored cells show $S^{1}_0$, $S^{2}_0$, and $S^{3}_0$; the three sets may overlap.};
\end{tikzpicture}

%% file: images/table-had-v2.tex
% Preamble: \usepackage{tikz,amssymb}
% \usetikzlibrary{arrows.meta}
\begin{tikzpicture}[
  x=1cm,y=1cm,
  every node/.style={font=\scriptsize},
  flow/.style={-{Stealth[length=1.5mm]},line width=.5pt}
]
\def\W{5.75}
\def\rowH{0.26}
\pgfmathsetmacro{\cellW}{\W/13}
\pgfmathsetmacro{\halfW}{\W/2}
\colorlet{byteborder}{black!80}
\colorlet{setone}{red!80!black}
\colorlet{settwo}{blue!80!black}
\colorlet{setthree}{green!50!black}

% Position / family / set index / color
\def\assignments{%
  0/1/0/setone,1/1/1/setone,2/1/2/setone,%
  3/2/0/settwo,4/2/1/settwo,5/2/2/settwo,%
  6/3/0/setthree,7/3/1/setthree,8/3/2/setthree,%
  9/1/0/setone,10/1/1/setone,11/1/2/setone,12/2/0/settwo}

% A strip of individually labeled symbols
\def\symbolstrip#1#2#3#4#5{%
  \draw[draw=byteborder,fill=#1,line width=.5pt]
    (#2,{#3-.275}) rectangle ({#2+(#4+1)*\cellW},{#3+.275});
  \foreach \i in {0,...,#4}{%
    \ifnum\i>0
      \draw[draw=byteborder,draw opacity=.25,line width=.4pt]
        ({#2+\i*\cellW},{#3-.275}) -- ++(0,.55);
    \fi
    \node[font=\tiny,inner sep=0pt]
      at ({#2+(\i+.5)*\cellW},#3) {$#5_{\i}$};
  }%
}

% Statement and encoding
\pgfmathsetmacro{\messageLeft}{2*\cellW}
\node[anchor=east] at ({\messageLeft-.08},3.10) {$M$};
\symbolstrip{white}{\messageLeft}{3.10}{8}{b}
\draw[flow] (\halfW,2.73) -- (\halfW,1.73)
  node[midway,right=2pt] {Encoding};

\node[anchor=east] at (-.08,1.35) {$c(M)$};
\symbolstrip{black!5}{0}{1.35}{12}{c}

% Assignment strip
\node[anchor=east,font=\tiny] at (-.08,.55) {Assignment};
\foreach \pos/\fam/\idx/\col in \assignments {
  \draw[draw=\col,fill=\col!8,line width=.4pt]
    ({\pos*\cellW},.275) rectangle ({(\pos+1)*\cellW},.825);
  \node[font=\tiny,text=\col,inner sep=0pt]
    at ({(\pos+.5)*\cellW},.55) {$S^{\fam}_{\idx}$};
}

% Representative party rows and omitted ranges
\foreach \partyA/\partyB/\partyC/\slot in {
  0/0/0/0,0/0/1/1,0/0/2/2,1/1/1/4,2/2/0/6,2/2/1/7,2/2/2/8
}{
  \pgfmathsetmacro{\rowY}{-\slot*\rowH}
  \node[anchor=east,font=\tiny] at (-.08,\rowY) {$p_{\partyA,\partyB,\partyC}$};
  \draw[draw=black!15,line width=.35pt]
    (0,{\rowY-\rowH/2}) rectangle (\W,{\rowY+\rowH/2});
  \foreach \pos/\fam/\idx/\col in \assignments {
    \ifcase\fam\or\let\partyidx\partyA\or\let\partyidx\partyB\or\let\partyidx\partyC\fi
    \ifnum\partyidx=\idx\relax
      \draw[draw=\col!35,fill=\col!8,line width=.35pt]
        ({\pos*\cellW},{\rowY-\rowH/2})
        rectangle ({(\pos+1)*\cellW},{\rowY+\rowH/2});
      \node[font=\tiny,text=\col,inner sep=0pt]
        at ({(\pos+.5)*\cellW},\rowY) {$\checkmark$};
    \else
      \ifnum\pos>0
        \draw[draw=black!15,line width=.35pt]
          ({\pos*\cellW},{\rowY-\rowH/2}) -- ++(0,\rowH);
      \fi
    \fi
  }
}
\foreach \slot in {3,5}{
  \pgfmathsetmacro{\rowY}{-\slot*\rowH}
  \foreach \dy in {-.065,0,.065}{
    \fill[black!55] (-.17,{\rowY+\dy}) circle[radius=.24pt];
    \foreach \pos in {0,...,12}{
      \fill[black!45] ({(\pos+.5)*\cellW},{\rowY+\dy})
        circle[radius=.22pt];
    }
  }
}

% Attestation threshold
\pgfmathsetmacro{\attestY}{-8*\rowH-.56}
\node[anchor=east,font=\tiny] at (-.08,\attestY) {$\mathsf{qAttest}$};
\draw[draw=byteborder,fill=black!5,line width=.5pt]
  (0,{\attestY-.275}) rectangle (\W,{\attestY+.275});
\node[font=\tiny] at (\halfW,\attestY) {Any collection of $17$ qShares};
\end{tikzpicture}

%% file: accountability.tex
\section{Accountability}
\label{sec:accountability}

If two valid qAttests on $M \neq M'$ appear for the same context, overlapping signers whose assigned
bytes differ can be held accountable, but those whose bytes match are
indistinguishable from honest share replay.
Accountability is thus limited by the maximum number of
parties whose assigned bytes can match across any
$M \neq M'$ (at most $f$, since every $f+1$ parties
determine $M$). Forging a conflicting qAttest requires
corrupting at least $2f+1$ minus this match count. When $n=3f+1$, any two qAttests share at least $f+1$ signers. As a result, where $f$ parties' codeword bytes potentially match in $M$ and $M'$, forging still requires
$f+1$ corruptions, yet only one is provably
exposed at $n=3f+1$, versus $f+1$ with full signatures.

Stronger accountability can however be provided in specific instances of QUASI
through several simple techniques. Because deterministic
assignments are not unique, spreading assignments evenly
can sharply lower this match count.
First, in Section~\ref{sec:det-exclusive}, balancing stripe
lengths lowers worst-case codeword overlap: at $n=70, d=2$,
splitting the $32$-byte statement evenly into two $16$-byte
stripes instead of $24$ and $8$ bytes ensures any differing
stripe matches on at most $15$ parties rather than $23$,
raising accountability from $1$ to $9$ detected corruptions. Second, in
Section~\ref{sec:det-single}, cycling assignments across
all $187$ bytes instead of stacking cohorts on the same
positions lowers byte multiplicity, raising accountability
at $n=284, d=1$ from $1$ to $32$ detected corruptions.
Third, in Section~\ref{sec:det-had}, keeping the
full $243$ parties already exposes $7$ corrupted parties;
when pruning to $n=217$, removing a dispersed set of labels
rather than a contiguous one raises accountability from $1$
to $6$ detected corruptions. 

Finally, 
%where minimal parameters leave no layout slack (such as $n=94, d=1$), 
more generally increasing $d$ offers a direct
tradeoff. For example, using $d=2$ balanced stripes at $n=94$ increases
accountability from $1$ to $17$ detected corruptions, at
the cost of doubling each party's contribution size
(reducing savings from $32\times$ to $16\times$).

%% file: related-works.tex
\section{Related works}\label{sec:related-works}

% \MI{Stopped here for now, need to make above more "scientific"}

This work follows the approach introduced by QUASI~\cite{ioffe2026quasi}. The construction is based on the observation that parties need only authenticate a portion of the message. QUASI lies at the intersection of digital signature schemes and consensus protocols, using hash-based signatures to attest to statements already validated by a quorum. Our deterministic constructions use error-correcting codes and combinatorial assignments to ensure that the symbols authenticated by any $f+1$ honest parties uniquely determine the statement. We therefore review related work in these four areas.

\subsection{Threshold signatures} QUASI draws on threshold signatures and provides the weaker security guarantee called weak-$f$-unforgeability. More broadly, QUASI shares design features with threshold signature, multisignature, and aggregate signature schemes, all of which combine contributions from multiple signers into a publicly verifiable result. 

In the threshold-signature model introduced by Desmedt and Frankel~\cite{DesmedtFrankel91}, a particular group uses a single public key, and individual parties hold portions of the corresponding signing keys. Any $t$ valid contributions can be combined to produce an ordinary signature that verifies under the group public key. The resulting signature typically does not reveal which parties contributed, preserving signer anonymity. However, the construction requires the parties to coordinate key generation and distribution prior to the signing step. Examples of threshold signature schemes include threshold RSA~\cite{Shoup2000}, threshold BLS~\cite{Boldyreva2003}, threshold ECDSA~\cite{GennaroGoldfeder2020} as well as FROST~\cite{KomloGoldberg2020}, which is a threshold variant of Schnorr signing. 

Multisignatures remove the need for joint key generation and distribution, allowing parties to independently generate their signing keys, formalized by Micali, Ohta, and Reyzin~\cite{MicaliOhtaReyzin01}. A multisignature certifies that a specified set of participants signed the same message and provides a group public key to verify the signature. Examples of multisignature schemes include Bellare--Neven~\cite{BellareNeven2006}, MuSig~\cite{MaxwellPoelstraSeurinWuille2019}, MuSig2~\cite{NickRuffingSeurin2021}, and BLS multisignatures~\cite{BonehDrijversNeven2018}. Boneh et al.~\cite{BonehGentryLynnShacham03} introduced aggregate signatures to combine signatures on potentially distinct messages. When all signers endorse the same message, the aggregate signature serves a purpose similar to that of a multisignature. For this same-message setting, Micali et al.~\cite{micali2021compact} construct compact certificates that allow a verifier to check only a subset of the signatures while obtaining assurance that signers with sufficient total weight signed the message.

More recent advancements have explored post-quantum threshold signing using hash-based signatures.  Kelsey et al.~\cite{kelsey2025threshold}  describe a construction in which a trusted dealer distributes shares of precomputed one-time signing secrets. An aggregator combines the contributions to reconstruct the signature values selected by the message. PRAWNS~\cite{BonehEtAl2026PRAWNS} follows a related preprocessing and reconstruction approach based on threshold pseudorandom functions. Moreover, Kondi and Kumar~\cite{impossibility2026} prove that standard hash-based signatures such as XMSS and SLH-DSA, and even two-party Winternitz signing, cannot be threshold-signed with only black-box access to the hash function, ruling out plain-hash threshold schemes that preserve standard single-key signatures.

QUASI combines quorum-based aggregation with contributions that remain attributable to individual signers. Any set of mutually consistent contributions that meets the quorum requirement can produce a finalized attestation. The construction uses independently generated keys and preserves the familiar workflow of collecting and combining signer contributions. 

\subsection{Hash-based signatures}

The protocol's post-quantum security relies on the security of its underlying hash-based signatures. Lamport's one-time signature scheme~\cite{LOTS} introduced this approach by revealing selected secret values,  whose hashes appear in the public key. Winternitz one-time signatures ~\cite{WOTS} use hash chains to reduce the number of values revealed in a signature at the cost of additional hash computations. Multiple refinements of Winternitz constructions were introduced, such as WOTS+~\cite{hulsing2013wotsplus}. 
For very short inputs, our two-chain single-byte scheme recovers Winternitz's original proposal as described by Merkle~\cite{merkle1987digital}, while our shared 510-step checksum chain for two bytes is a systematic instance of constant-sum Winternitz encodings~\cite{zhang2023constantsum}, which avoid separate multi-symbol checksums without requiring digest randomization.

XMSS~\cite{xmss} and LMS/HSS~\cite{RFC8554} extend the use of one-time signatures to support signing multiple messages under a single public key, both covered by NIST SP 800-208~\cite{SP800-208}. These two schemes maintain signing state to prevent reuse of one-time keys. SPHINCS+, standardized as SLH-DSA in FIPS 205~\cite{slhdsa}, combines FORS, WOTS+, and hypertrees to achieve statelessness at the cost of using larger signatures. More recent work on leanSig~\cite{LeanSigNote} and leanXMSS~\cite{EIP8450} targets post-quantum blockchain consensus, with leanVM~\cite{leanVM} providing a way to aggregate signature verification through proofs. In these systems, compact aggregation across independent signers requires an additional mechanism. 

Succinct proof systems offer another way to compress evidence of signature verification. In STARK~\cite{BenSassonEtAl18} the prover commits to an execution trace using Merkle trees, and the verifier checks algebraic constraints that encode the correct execution. When configured for zero-knowledge, such a system can prove that an ECDSA signature verifies while keeping the signature and public key private~\cite{RiscZero}. Alternative solutions are provided by PLONK~\cite{plonk}, Plonky2~\cite{Plonky2}, and Flock~\cite{flock}, which offer different approaches to improving  proof generation efficiency. For example, Flock focuses on proving batches of cryptographic hash computations efficiently. 

QUASI compresses signer contributions into compact quorum attestations using independently generated keys. The resulting attestation can also be verified using proof systems, which allows the two approaches to be combined for even further compression.

\subsection{Quorum-based protocols}

An attestation combines partial signatures from a quorum of participants, following the quorum structure used in Byzantine consensus protocols. 

Byzantine quorum systems, introduced by Malkhi and Reiter~\cite{MalkhiReiter98}, are a basic tool for coordinating replicas in the presence of faulty participants. With $3f{+}1$ parties and at most f Byzantine faults, any two quorums of size $2f{+}1$ share at least $f{+}1$ members. Their intersection therefore contains at least one honest party. Quorums support Byzantine reliable broadcast~\cite{bracha1987}, fault-tolerant storage and register emulation~\cite{MalkhiReiter98}, and payment systems such as FastPay~\cite{fastpay}, Stingray~\cite{stingray}, and Sui~\cite{sui-lutris}.

Quorum intersection also underpins Byzantine consensus protocols. Castro and Liskov’s Practical Byzantine Fault Tolerance protocol~\cite{pbft} established a practical approach to reaching agreement through quorum votes. HotStuff~\cite{hotstuff} uses threshold signatures to collect those votes into compact quorum certificates, supporting linear communication complexity in the optimistic case. Whether hash-based signatures can be aggregated into certificates whose size grows sublinearly with the number of signers in a HotStuff-like protocol remains an open question.

Information-theoretic BFT protocols such as IT-HotStuff~\cite{IT-hotsuff}, TetraBFT~\cite{tetrabft}, Forget-IT~\cite{forgetit}, Simple-IT~\cite{simpleit}, Quintus~\cite{quintus}, and Quantum Cadence~\cite{quantumcadence} reach consensus using authenticated point-to-point channels in place of digital signatures. Channel authentication lets participants verify the origin of messages they receive directly. External clients need a separate mechanism to verify the outcome independently.

QUASI provides that mechanism by generating publicly verifiable post-quantum attestations for statements that a quorum has already validated. It operates at the attestation layer, so both traditional and signature-free quorum protocols can use it to certify their outcomes externally without changing how they reach agreement.

\subsection{Coding and combinatorial assignments}
Our deterministic constructions also connect to classical information dispersal and combinatorial design. Information dispersal algorithms~\cite{rabin1989ida} and distributed fingerprints~\cite{krawczyk1993fingerprints} apply Reed--Solomon coding to split large data across servers so a threshold of fragments suffices for reconstruction; deterministic QUASI inverts this role, applying coding to a short, publicly known statement so that any $f+1$ honest partial shares uniquely bind it, with striping in \Cref{sec:det-exclusive} acting as threshold-$(f+1)$ dispersal. Our compact label construction relies on linear orthogonal arrays of strength three~\cite{bosebush1952,hedayat1999oa}, and the general parity lower bound of \Cref{lem:counting} is an instance of the K\H{o}v\'ari--S\'os--Tur\'an double-counting argument~\cite{kovari1954}.

%% file: discussion.tex
\section{Discussion}

This work follows the contributions of QUASI by developing deterministic constructions that preserve the same API and build on the same strategy of assigning each party a subset of symbols to authenticate. QUASI identified deterministic assignments that tolerate symbol flips as an open direction, which this paper is resolving. The results of these constructions are particularly staggering for small and medium-sized systems. %where the set of parties stays the same or changes insignificantly from round to round.  

We present three versions of deterministic constructions, two are optimized for signature-share size with varying system sizes, and a third one is optimized for encoding length. This demonstrates the versatility of QUASI,  allowing parameters to be chosen for different use cases. In particular, our constructions demonstrated how to account for the total number of parties, per-party contributions, and the expansion factor. They can be further extended to optimize for other metrics. Additionally, parameters can also vary depending on the adversary models and amount of corresponding Byzantine or crashed parties.  

To prevent harm to systems relying on QUASI and to honest signers using it, it is crucial to fully evaluate the design decisions. The intended system size, fault threshold per-party contributions, coordinate assignments, and codeword length must jointly satisfy the strict coverage requirement. Otherwise, an adversary can produce an accepted attestation for a statement different from the one the honest parties validated. Additionally, as demonstrated in \Cref{sec:accountability}, an honest party's qShare can appear in two conflicting attestations. Before penalizing the signer, the protocol should require evidence that the signer authenticated different byte strings in the same signing context.

Although this is stated to be orthogonal, key management is a central question for an end-to-end implementation and evaluation. The solution must be designed to determine how to store the keys and associated values used by each construction and how to make them verifiable. Direct use of XMSS-like key management can inhibit the benefits of the scheme due to the growing size of the public key. 
Presently, what erodes QUASI's savings is the per-signature Merkle authentication path ($\log_2 \texttt{tree}$ hashes per qShare, which can outweigh a 2--3 hash QOTS share) together with key-generation/state overhead. QUASI motivates work on improving these scheme.

The question of whether it is possible to design a signature scheme using this primitive remains open. QUASI's close nature to threshold signatures, aggregate signatures, and multisignatures suggests that such a construction can be possible. However, pursuing this direction will require exploring additional tools and mechanisms.  

Deterministic attestation is well suited to quorum-based consensus protocols. Depending on the protocol, QUASI can serve as an external attestation layer or be integrated into a protocol step. For either of the options, the protocol's safety and liveness arguments must establish which guarantees are required and clarify the tradeoffs of using QUASI. 

Finally, the smaller contributions of parties benefits SNARK-based aggregations (e.g., for leanVM~\cite{leanVM}) directly: QUASI cuts the hash-chain verifications proved per signer inside the circuit by the same factor $m/d$ of the signature-share reduction, it simply makes per-party signature share smaller and proportionally incurring fewer hash verifications. An end-to-end comparison would measure the cost of proving that a deterministic quorum verifies against the cost of proving that a quorum of full hash-based signatures verifies under comparable security parameters. 